%% file: Paper.tex
\documentclass[aps,prd,twocolumn,superscriptaddress,nofootinbib,floatfix]{revtex4-2}

\usepackage{amsmath,amssymb,amsthm}
\usepackage{array} %
\usepackage[colorlinks=true,citecolor=blue,linkcolor=blue,urlcolor=blue]{hyperref}
\usepackage[normalem]{ulem}
\usepackage[dvipsnames]{xcolor}
\usepackage{orcidlink}

\usepackage{graphicx}
\usepackage[section]{placeins}

\usepackage{booktabs}
\usepackage{multirow}

\newcommand{\given}{\,|\,}
\input{generated_tables/numerical_audit.tex}
\input{generated_tables/restricted_mode_values.tex}

\begin{document}

\title{Mapping Systematic Biases in Gravitational-Wave Parameter Estimation}

\newcommand{\URI}{\affiliation{Department of Physics, East Hall, University of Rhode Island, Kingston, RI 02881, USA}}
\newcommand{\uriIACR}{\affiliation{Institute for AI and Computational Research, Carothers Library, University of Rhode Island, Kingston, RI 02881, USA}}
\newcommand{\AEI}{\affiliation{Max Planck Institute for Gravitational Physics (Albert Einstein Institute), Am Mühlenberg 1, 14476 Potsdam, Germany}}
\newcommand{\UoN}{\affiliation{Nottingham Centre of Gravity \& School of Mathematical Sciences, University of Nottingham, University Park, Nottingham, NG7 2RD, United Kingdom}}

\author{Samuel~Clyne~\orcidlink{0009-0007-2357-9958}}
\URI

\author{Michael~Pürrer~\orcidlink{0000-0002-3329-9788}}
\URI
\uriIACR

\author{Nihar~Gupte~\orcidlink{0000-0002-7287-5151}}
\AEI

\author{Stephen~R.~Green~\orcidlink{0000-0002-6987-6313}}
\UoN

\author{Lorenzo~Pompili~\orcidlink{0000-0002-0710-6778}}
\UoN

\author{Annalena~Kofler~\orcidlink{0009-0008-5938-6215}}
\AEI
\affiliation{Max Planck Institute for Intelligent Systems, Tübingen, Germany}

\begin{abstract}
As gravitational-wave detector sensitivities improve, small discrepancies between waveform models and true signals can produce systematic biases in inferred source properties. However, waveform differences do not necessarily translate into parameter biases. We perform a large-scale study of zero-noise binary black hole injections using Dingo, comparing phenomenological and effective-one-body waveform families against numerical relativity surrogate baselines across both aligned-spin and spin-precessing regimes. We quantify multidimensional bias with the empirically calibrated squared Mahalanobis distance, a covariance-aware parameter-space metric, and compare it with the standard indistinguishability criterion. At high aligned spin and asymmetric mass ratio, both waveform families exceed the calibrated bias threshold for the majority of injections. In both the aligned-spin and precessing sets, roughly half of the recoveries flagged by the standard indistinguishability criterion remain below this threshold. These results motivate evaluating waveform models with calibrated, covariance-aware parameter-bias diagnostics alongside waveform mismatch to identify where modeling errors compromise source inference.
\end{abstract}

\maketitle

\section{Introduction}
Since the first detection in 2015~\cite{LIGOScientific:2016aoc}, the rapidly expanding catalog of gravitational-wave signals has transformed compact-binary observations into a powerful probe of the universe~\cite{LIGOScientific:2018mvr,LIGOScientific:2020ibl,KAGRA:2021vkt,LIGOScientific:2025slb,LIGOScientific:2026wfs}. To infer the physical properties of astrophysical sources, it is necessary to have not only reliable data analysis techniques, but also waveform models that precisely mimic the true signal. No waveform model is perfect, and discrepancies that are negligible at current detector sensitivities can become significant as observational signal-to-noise ratios (SNRs) increase. This concern will become increasingly important as upgrades to Advanced LIGO and Advanced Virgo improve the sensitivity of the current network, and as next-generation ground-based detectors such as Cosmic Explorer and the Einstein Telescope access substantially higher-SNR signals~\cite{LIGOScientific:2014pky,VIRGO:2014yos,Reitze:2019iox,Punturo:2010zz}. Similar waveform-accuracy requirements will apply to massive black-hole binaries observed by the space-based LISA mission~\cite{LISA:2017pwj}. Quantitative studies by Pürrer \& Haster~\cite{Purrer:2019jcp} as well as Dhani et al.~\cite{Dhani:2024jja} have shown that waveform-induced parameter biases exceed statistical uncertainties at next-generation SNRs.

Although these concerns become more pressing at next-generation sensitivities, it is clear that current detections can already be impacted by modeling error. Waveform models are particularly challenged by unequal-mass binaries, whose signals contain more pronounced higher-order harmonics, and by systems with strong spin precession. Differences in modeling these features can affect the recovered source parameters, especially at high SNR~\cite{Varma:2016dnf,Krishnendu:2021cyi,Ramos-Buades:2020noq}. The high-spin event GW231123\_135430 provides a clear example of waveform-dependent source inference~\cite{LIGOScientific:2025rsn,Jan:2025zcm,Bini:2026kwz,Chandra:2026voe,Wang:2026lur}. GW190412 and GW190814 exhibited clear higher-mode content~\cite{LIGOScientific:2020stg,LIGOScientific:2020zkf}, while the inferred precession in GW200129\_065458~\cite{KAGRA:2021vkt} was found to depend on both data-quality choices and the waveform family employed~\cite{Hannam:2021pit,Payne:2022spz}. Waveform-dependent interpretations have also been reported for GW190521~\cite{LIGOScientific:2020iuh,LIGOScientific:2020ufj,Nitz:2020mga,Romero-Shaw:2020thy,Estelles:2021jnz,Miller:2023ncs,Pompili:2026yxq,Jan:2026mnp} and GW230529\_181500~\cite{LIGOScientific:2024elc}. More recent analyses of GW241011\_233834 and GW241110\_124123 also report waveform-dependent parameter estimates, although the differences remain statistically consistent~\cite{LIGOScientific:2025brd}. These examples highlight the need for accurate descriptions of subdominant harmonic modes and spin-precession dynamics in waveform models~\cite{Chatziioannou:2019dsz,CalderonBustillo:2015lrt,Graff:2015bba,Ramos-Buades:2020noq}.

Beyond individual events, small biases can accumulate across a catalog, distorting inferred population hyperparameters and our understanding of binary formation channels and evolutionary histories~\cite{Wysocki:2018mpo,Kapil:2024zdn,Das:2026glo}. Near the lower mass gap, such biases may also affect whether a compact object is interpreted as a neutron star or a black hole~\cite{Mandel:2015spa,Littenberg:2015tpa}. Waveform systematics also pose a serious threat to precision tests of general relativity~\cite{LIGOScientific:2021sio,LIGOScientific:2026qni,LIGOScientific:2026fcf,LIGOScientific:2026wpt,LIGOScientific:2026oim}: if waveform models fail to accurately capture the structure of the true signal, we risk falsely attributing modeling errors to deviations from general relativity, at both the event and catalog levels~\cite{Moore:2021eok,Purrer:2019jcp,Gupta:2024gun}.

Despite these issues, conventional diagnostics used to assess systematic bias in parameter estimation are incomplete. The standard indistinguishability criterion states that two waveforms are considered indistinguishable if their mismatch is below a threshold that depends on the SNR of the observation~\cite{Lindblom:2008cm}. This criterion is known to be \emph{conservative}~\cite{Toubiana:2024car,Thompson:2025hhc}, as it measures the total waveform discrepancy in data space while parameter bias is driven by the component of that discrepancy that can be absorbed by shifting the source parameters. Similarly, evaluating 1D marginal posteriors can be misleading, as it ignores the complex correlations that are inherent in the high-dimensional parameter space of binary black holes (BBHs)~\cite{Thrane:2018qnx}. Neither diagnostic therefore directly measures displacement within the full joint posterior.

To address the limitations of conventional diagnostics, we map multidimensional parameter bias using an empirically calibrated, covariance-aware metric: the squared Mahalanobis distance~$D^2_M$~\cite{Mahalanobis_paper}. We evaluate the performance of two primary waveform families: phenomenological (\texttt{IMRPhenomXHM}~\cite{Garcia-Quiros:2020qpx}, \texttt{IMRPhenomXPHM}~\cite{Pratten:2020ceb}) and effective-one-body (\texttt{SEOBNRv5HM}~\cite{Pompili:2023tna}, \texttt{SEOBNRv5PHM}~\cite{Ramos-Buades:2023ehm}) against a numerical relativity (NR) surrogate baseline~\cite{Varma:2018mmi,Varma:2019csw}.
Our analysis covers both aligned-spin and spin-precessing regimes across a structured grid of mass ratios $q$, spin magnitudes, and inclination angles $\theta_{JN}$.

Evaluating \(D_M^2\) systematically across these grids requires a full parameter-estimation analysis for every injection. Conventional stochastic approaches, including Markov chain Monte Carlo (MCMC)~\cite{Hastings:1970aa,Metropolis:1953am} and nested sampling~\cite{Skilling:2006gxv,Speagle:2019ivv}, as implemented in frameworks such as LALInference~\cite{Veitch:2014wba,lalsuite} and Bilby~\cite{Ashton:2018jfp}, can require millions of likelihood evaluations per signal. Applying these methods across the full injection campaign would therefore be computationally expensive.

To overcome this bottleneck, we use Dingo~\cite{Dax:2021tsq,Dax:2021myb,Dax:2022pxd,Dax:2024mcn} (Deep INference for Gravitational-wave Observations), a Python package for gravitational-wave parameter estimation using neural posterior estimation~\cite{Papamakarios:2016ctj,Lueckmann2017,Greenberg2019}. This simulation-based inference approach~\cite{Cranmer:2019eaq} trains deep neural networks on simulated data to approximate the posterior distribution conditioned on the observed strain. Dingo's flexibility and amortized inference have enabled applications across a growing range of gravitational-wave analyses. These include inference for long-duration binary-neutron-star signals~\cite{Dax:2024mcn}, massive black-hole binaries in the LISA band~\cite{Spadaro:2026evb}, high-redshift binary black holes in simulated next-generation detector networks~\cite{Santoliquido:2025lot,Santoliquido:2025aiq}, and catalog-scale analyses of orbital eccentricity~\cite{Gupte:2024jfe,Gupte:2026whi}. Recent developments such as \mbox{Dingo-T1} further extend the framework by using a transformer encoder that can accommodate varying detector configurations, frequency bands, and missing data within a single trained model~\cite{Kofler:2025dux}. In this work, we leverage Dingo's computationally efficient amortized inference to perform a large injection campaign comprising 624 separate parameter-estimation analyses.

We compare waveform-induced parameter biases across models with conventional 1D marginal bias checks as well as the empirically calibrated \(D_M^2\). Additionally, we compare \(D_M^2\) and the standard mismatch-based indistinguishability criterion to test whether waveform disagreement in data space predicts the bias that appears in parameter space. We find that the standard criterion frequently flags waveform differences that leave the multivariate parameter displacement below the calibrated $D_M^2$ threshold, although this conservatism weakens in some higher-spin and more strongly precessing regimes.

The remainder of this paper is organized as follows. In
Sec.~\ref{sec:Methods}, we describe the inference pipeline and injection
study, define the squared Mahalanobis distance $D_M^2$ and its empirical
calibration, and relate it to the standard mismatch-based
indistinguishability criterion. Section~\ref{sec:aligned_spin_higher_mode_models}
presents the aligned-spin results and Sec.~\ref{sec:Spin_Precessing_Models}
the spin-precessing results; in each, we calibrate the $D_M^2$ threshold,
examine 1D marginal biases, map $D_M^2$ across the injection grid, and
compare it with the waveform mismatch. We discuss the implications in
Sec.~\ref{sec:discussion_conclusions}.

\section{Methods}
\label{sec:Methods}

In this section, we describe the methodology for studying the impact of waveform systematics on parameter estimation. We first summarize the inference pipeline, waveform models, and injection design. We then introduce the bias diagnostics used in our analysis, relating the covariance-aware Mahalanobis distance \(D_M^2\) to waveform indistinguishability and calibrating its operational threshold using same-model recoveries.

\subsection{Parameter Estimation with Dingo}
\label{subsec:PE}

Dingo trains a conditional normalizing flow~\cite{Papamakarios:2019fms,Kobyzev:2019ydm} $q(\theta \given d)$ to approximate the posterior distribution~$p(\theta \given d)$ over the source parameters~$\theta$ conditioned on the observed strain data~$d$. An embedding network processes the strain data into the representation used to condition the flow. We train one network per waveform model, each on a dataset generated with that model's own approximant, so that the neural proposal and the importance-sampling target share a waveform model in every recovery. Six networks are used in total: \texttt{NRHybSur3dq8}, \texttt{IMRPhenomXHM}, and \texttt{SEOBNRv5HM} for the aligned-spin analysis, and \texttt{NRSur7dq4}, \texttt{IMRPhenomXPHM}, and \texttt{SEOBNRv5PHM} for the precessing analysis. The training priors and dataset sizes are summarized in Table~\ref{tab:training_priors}. The upfront training cost of $\mathcal{O}(\mathrm{week})$ is amortized across the injections analyzed with each network. Once trained, each network can generate initial posterior samples in seconds to minutes for events within its training domain.

\begin{table}[t]
\centering
\caption{Training priors for the Dingo networks. Intrinsic parameters are
sampled when the waveform dataset is generated; extrinsic parameters are
sampled at train time. Mass priors are uniform in component masses. The spin
priors extend beyond the $0.8$ spin magnitude over which the two
numerical-relativity surrogates are calibrated.}
\label{tab:training_priors}
\renewcommand{\arraystretch}{1.2}
\resizebox{\columnwidth}{!}{%
\begin{tabular}{@{}lcc@{}}
\toprule
\textbf{Parameter} & \textbf{Aligned-spin} & \textbf{Precessing} \\
\midrule
Chirp mass, $\mathcal{M}_c\,[M_\odot]$   & $[15, 80]$   & $[25, 80]$ \\
Mass ratio, $q$                          & $[0.125, 1]$ & $[0.18, 1]$ \\
Component masses, $m_{1,2}\,[M_\odot]$   & $[10, 200]$  & $[10, 200]$ \\
Spin magnitudes                          & $\chi_{1,2}\in[0, 1]$ & $a_{1,2}\in[0, 0.99]$ \\
Spin tilts, $\theta_{1,2}$               & $0$          & $[0, \pi]$ \\
Inclination, $\theta_{JN}$               & $[0, \pi]$   & $[0, \pi]$ \\
Distance, $d_L\,[\mathrm{Mpc}]$          & $[100, 1000]$ & $[100, 1000]$ \\
Coalescence time, $t_c\,[\mathrm{s}]$    & $[-0.1, 0.1]$ & $[-0.1, 0.1]$ \\
Sky location, polarization               & Isotropic    & Isotropic \\
\midrule
\textbf{Training waveforms}              & \textbf{$5\times10^6$} & \textbf{$10^7$} \\
\bottomrule
\end{tabular}%
}
\end{table}

Dingo posterior samples are post-processed using importance sampling (IS)~\cite{Dax:2022pxd} to correct residual differences between the neural-network proposal $q(\theta \given d)$ and the target posterior $p(\theta \given d)$. For samples $\theta_i \sim q(\theta \given d)$, we assign the importance weights
\begin{equation}
  w_i
  = \frac{\mathcal{L}(d \given \theta_i)\,\pi(\theta_i)}
           {q(\theta_i \given d)},
\label{eq:dingo-importance-weights}
\end{equation}
where $\mathcal{L}(d \given \theta)$ is the likelihood and $\pi(\theta)$ is the prior. The effective sample size (ESS) can be computed directly from importance weights
\begin{equation}
    n_{\mathrm{eff}} = \frac{(\sum_i w_i)^2}{\sum_i w_i^2},
\label{eq:neff}
\end{equation}
and is a useful diagnostic to measure the quality of the proposal distribution.

We require every retained injection either to reach $n_{\mathrm{eff}}\ge5000$ or to pass a weight-clipping diagnostic that checks the stability of the posterior marginals, covariance, and $D_M^2$ (Appendix~\ref{app:weight_clipping}). All reported results use the original, unclipped importance weights. Depending on the speed of the waveform approximant, importance sampling can take on the order of hours.

We refer to this retention requirement as the sampling-quality cut, and
to the configurations in each regime that pass it for all three models
as the common grid; all cross-model comparisons use the common grid.

\subsection{Waveform Models}
\label{waveform models}

We use NR surrogate waveforms as true signals and recover them using phenomenological and effective-one-body~\cite{Buonanno:1998gg,Buonanno:2000ef,Damour:2001tu,Damour:2012mv} template models~\cite{Ajith:2009bn,Hannam:2013oca,Khan:2015jqa,Pratten:2020ceb,Pratten:2020fqn}. For the aligned-spin analysis, we use \texttt{IMRPhenomXHM}~\cite{Garcia-Quiros:2020qpx} and \texttt{SEOBNRv5HM}~\cite{Pompili:2023tna}. For the spin-precessing analysis, we use \texttt{IMRPhenomXPHM}~\cite{Pratten:2020ceb} and \texttt{SEOBNRv5PHM}~\cite{Ramos-Buades:2023ehm}. Both model families provide accurate approximations of gravitational waves with a reduced computational cost compared to numerical relativity, making them ideal for the millions of evaluations required in Bayesian inference~\cite{Veitch:2014wba,Ashton:2018jfp}.

We generate reference signals using \texttt{NRHybSur3dq8}~\cite{Varma:2018mmi} and \texttt{NRSur7dq4}~\cite{Varma:2019csw} for aligned and spin-precessing signals, respectively. The \texttt{NRHybSur3dq8} waveform model uses post-Newtonian and EOB waveforms in the early inspiral, which are smoothly connected to an NR waveform. It is trained on non-precessing systems with mass ratios up to $1/q=8$ and spin magnitudes of $0.8$, but can be evaluated in extrapolation up to $1/q=10$ and spin magnitudes of $1$. Extrapolation tests against NR include spins as large as $0.998$. \texttt{NRSur7dq4} describes precessing systems with mass ratios up to $1/q = 4$ and spin magnitudes of 0.8. As with the aligned-spin model, \texttt{NRSur7dq4} can be evaluated in extrapolation up to $1/q=6$ and spin magnitudes of $1$. Both surrogates carry their own error with respect to NR. For
\texttt{NRHybSur3dq8}, 95th-percentile mismatches against the hybridized NR
waveforms remain below $\sim3\times10^{-4}$ over
$2.25\,M_\odot \le M \le 300\,M_\odot$~\cite{Varma:2018mmi}, while for
\texttt{NRSur7dq4} the 95th-percentile mismatches against NR are
$\lesssim 8\times10^{-3}$ over $50\text{--}200\,M_\odot$~\cite{Varma:2019csw};
both are computed with the aLIGO design sensitivity curve. The precessing
reference is therefore roughly an order of magnitude less accurate than the
aligned-spin one, and at the SNRs of our precessing grid its error budget is
comparable to the indistinguishability threshold $n_p/(2\rho^2)$ of
Eq.~\eqref{eq:standard-indistinguishability} itself.
Measured mismatches at or below this scale should not be attributed to the
recovery model alone.

The aligned-spin grid lies within the training domain of
\texttt{NRHybSur3dq8}, extending to its boundaries at \(1/q=8\) and
\(\chi_{1,2}=0.8\). The \(a_1=0.9\) portion of the precessing grid, however,
lies outside the spin-training domain of \texttt{NRSur7dq4}. The recovery
models inherit NR calibration through their aligned-spin baselines, but
the versions used here are not calibrated against precessing NR simulations.
Comparisons in this subset therefore involve an extrapolated reference
surrogate, and the measured differences cannot be attributed uniquely to
error in the recovery model.
Nevertheless, comparisons against high-spin NR simulations in
Ref.~\cite{LIGOScientific:2025rsn} found \texttt{NRSur7dq4} generally more faithful than
the other waveform models tested, although it did not meet that study's
conservative accuracy criterion in about $10\%$ of cases with spins above
$0.8$.

Phenomenological models use piecewise, closed-form expressions to describe the amplitude and phase of gravitational-wave signals across inspiral, merger, and ringdown regimes. \texttt{IMRPhenomXHM}~\cite{Garcia-Quiros:2020qpx} describes quasi-circular, non-precessing binaries and incorporates subdominant harmonics calibrated against numerical relativity and perturbative Teukolsky solutions. \texttt{IMRPhenomXPHM}~\cite{Pratten:2020ceb} extends this framework to precessing systems by twisting up aligned-spin waveform modes from a co-precessing frame into the inertial frame. This construction accounts for both subdominant harmonics and spin-precession. Throughout this work, we use the multiple-scale analysis (MSA) version of \texttt{IMRPhenomXPHM}.

The effective-one-body (EOB) framework maps the relativistic two-body problem onto the motion of a particle in an effective spacetime. \texttt{SEOBNRv5HM}~\cite{Pompili:2023tna} combines EOB dynamics with numerical-relativity calibration to model aligned-spin systems with higher-order modes. \texttt{SEOBNRv5PHM}~\cite{Ramos-Buades:2023ehm} extends the framework to generic spins by evolving the precessing dynamics in the time domain and rotating its co-precessing-frame modes into the inertial frame.

The aligned-spin models differ in mode content: both
\texttt{IMRPhenomXHM} and \texttt{SEOBNRv5HM} include fewer modes than the
\texttt{NRHybSur3dq8} reference.\footnote{\texttt{SEOBNRv5HM} supports the
(5,5) mode, but \texttt{pySEOBNR} disables it by default; both our
posterior-estimation and mismatch calculations used that default.}
Missing modes therefore contribute to the aligned-spin waveform
mismatch, particularly at high inclination and small mass ratio, although
Sec.~\ref{sec:aligned_spin_higher_mode_models} shows that the size of the
resulting parameter bias is set mainly by the modes the templates share with
the reference. In the precessing
analysis, all three models include inertial-frame modes with
$2\leq\ell\leq4$. In the co-precessing frame, however,
\texttt{IMRPhenomXPHM} and \texttt{SEOBNRv5PHM} model only the mode subsets
inherited from their respective aligned-spin counterparts. Additional
inertial-frame modes arise through the frame rotation, which mixes modes
with the same $\ell$ and different $m$~\cite{Pratten:2020ceb,Ramos-Buades:2023ehm}.
The common inertial-frame range therefore does not imply identical
co-precessing mode content.

\subsection{Setup of the Injection Study}
\label{subsec:injection grid}

The injection set is constructed over a grid in parameter space to systematically explore the influence of key physical parameters on waveform model performance. The detector network selected is HLV (LIGO Hanford, LIGO Livingston, and Virgo); for the LIGO detectors we use the updated Advanced LIGO design sensitivity curve~\cite{T1800044} for the noise power spectral density (PSD), while for Virgo we use the Advanced Virgo reference PSD~\cite{KAGRA:2013rdx}. A single synthetic PSD is constructed at each detector and held fixed across all injections to prevent changes in the PSD from influencing our analysis; analyses use $f \in [20, 2048]\,\mathrm{Hz}$ with segment duration $T = 8\,\mathrm{s}$. All waveform models used for training, injection generation, and recovery were configured with a starting frequency of $20\,\mathrm{Hz}$. We use the standard waveform-conditioning routines provided by LALSuite~\cite{lalsuite} and \texttt{pySEOBNR}~\cite{Mihaylov:2023bkc}, as appropriate for each model.

We analyze all injections in zero noise in order to isolate waveform systematics from noise variation. Because Dingo is trained on data containing detector noise, directly conditioning the network on noise-free strain would place it outside its training distribution. We therefore follow the procedure of Gupte
et al.~\cite{Gupte:2024jfe}: For each signal, Dingo is run on 100 independent Gaussian-noise realizations, with 5000 samples retained from each run. The
resulting $5\times10^5$ samples are pooled to train a single unconditional
proposal, from which we draw $10^6$ additional samples and reweight them
using the exact zero-noise likelihood. The same PSDs are used for signal
generation and likelihood evaluation.

In all cases, the chirp mass is held fixed at $35\,M_{\odot}$ as a representative GW150914-like high-mass binary scale. Because $\mathcal{M}_c$ is held fixed, the total mass increases along the
mass-ratio axis, from $80.4\,M_\odot$ at $1/q=1$ to $140.4\,M_\odot$ at
$1/q=8$, while the median network SNR falls by roughly $25\%$ over the same
range. Trends reported as a function of $1/q$ therefore conflate mass ratio
with total mass, and to a lesser extent with SNR.

We construct two distinct injection grids to evaluate the waveform models: an aligned-spin set and a spin-precessing set. The aligned-spin grid combines 10 inverse mass ratios, two shared component-spin magnitudes $\chi_1=\chi_2\in\{0.5,0.8\}$, and four inclination angles, giving 80 injections per model. All aligned-spin injections have a fixed luminosity distance of $500\,\mathrm{Mpc}$. The spin-precessing grid consists of 128 injections per model, varying the inverse mass ratio, primary spin magnitude, tilt angle, and inclination angle. Because the increased complexity of precessing signals degrades sampling efficiency, we fix the luminosity distance for this set at $900\,\mathrm{Mpc}$; the correspondingly lower SNR broadens the posterior distributions and increases the fraction of injections that successfully reach our target of 5000 effective samples. On the common grid (87 configurations), 166 of 261 (63.6\%) distance posteriors approach the $1000\,\mathrm{Mpc}$ upper prior bound. This shared boundary may affect distance--inclination posterior geometry. The precise parameter choices and resulting SNRs for both configurations are summarized in Table~\ref{tab:injection_grids}.

\begin{table}[htbp]
\centering
\caption{Parameter grids for the aligned-spin and spin-precessing injection sets.}
\label{tab:injection_grids}
\renewcommand{\arraystretch}{1.2}
\resizebox{\columnwidth}{!}{%
\begin{tabular}{@{}lcc@{}}
\toprule
\textbf{Parameter} & \textbf{Aligned-spin} & \textbf{Precessing} \\
\midrule
Inverse mass ratio, $1/q$           & \shortstack{$\{1,\,1.778,\,2.556,\,3.333,\,4.111,$\\$4.889,\,5.667,\,6.444,\,7.222,\,8\}$} & $\{1,\,2,\,3,\,4\}$ \\
Primary spin, $\chi_1, a_1$         & $\{0.5, 0.8\}$        & $\{0.5, 0.9\}$ \\
Secondary spin, $\chi_2, a_2$       & $\chi_2=\chi_1$       & $0$ \\
Primary tilt, $\theta_1$            & $0$                   & $\{0, \pi/6, \pi/3, \pi/2\}$ \\
Secondary tilt, $\theta_2$          & $0$                   & $0$ \\
Inclination, $\theta_{JN}$          & $\{0, \pi/6, \pi/3, \pi/2\}$ & $\{0, \pi/6, \pi/3, \pi/2\}$ \\
Distance, $d_L$                     & $500\,\mathrm{Mpc}$   & $900\,\mathrm{Mpc}$ \\
Network SNR, $\rho$ (Range)         & $\sim 25\text{--}149$ & $\sim 16\text{--}76$ \\
\midrule
\textbf{Total injections}           & \textbf{80}           & \textbf{128} \\
\bottomrule
\end{tabular}%
}
\end{table}

\subsection{Defining Posterior Centrality in High-Dimensional Spaces}
\label{subsec:Centraility}

We use the weighted geometric median as the posterior center for
measuring displacement from the injected parameters. It is a robust
multivariate generalization of the median that limits the influence of
distant posterior samples~\cite{cardot:hal-00558481}, defined by
\begin{equation}
  \hat{\mu} = \underset{y \in \mathbb{R}^d}{\text{arg min}} \sum_{i=1}^n w_i \|y - \theta_i\|_2,
  \label{eq:geometric_median}
\end{equation}
where $\theta_i$ are the $n$ posterior samples in the chosen parameter
space and $w_i$ are their importance weights. The geometric median is
rotationally invariant. We compute it using the \texttt{geom\_median}
package~\cite{pillutla:etal:rfa}, which implements a smoothed Weiszfeld
algorithm. Appendix~\ref{app:centrality} assesses the sensitivity of
$D_M^2$ to replacing this center with the weighted arithmetic mean or
the highest-likelihood posterior sample.

\subsection{Likelihood Indistinguishability}
\label{subsec:Likelihood_Indistinguishability}

To assess whether a waveform model is accurate, we must first define when two
signals are observationally indistinguishable. In a detector network, the
observed data are modeled as $d = s_0 + n$, where $s_0$ is the true signal and
$n$ is detector noise. For stationary Gaussian noise, differences between
signals are measured using the noise-weighted inner product
\begin{equation}
    (a|b)
    =
    4\,\mathrm{Re}
    \sum_k
    \int_{f_{\min}}^{f_{\max}}
    \frac{\tilde a_k(f)\tilde b_k^*(f)}{S_{n,k}(f)}\,df ,
    \label{eq:noise-weighted-inner-product}
\end{equation}
where the sum runs over detectors in the network and $S_{n,k}(f)$ is the
one-sided noise PSD of detector $k$. The optimal network
signal-to-noise ratio is $\rho = \sqrt{(s_0|s_0)}$.

For stationary Gaussian noise, the likelihood for a template waveform
$h(\theta)$ is
\begin{equation}
    \ln \mathcal{L}(\theta)
    =
    -\frac{1}{2} (d-h(\theta)|d-h(\theta))
    + \mathrm{const.}\,,
    \label{eq:gaussian-likelihood}
\end{equation}
where constants independent of $\theta$ are irrelevant for parameter inference.

We take a template waveform $h(\theta)$ to be \textit{indistinguishable}
from the true signal $s_0$ if replacing $s_0$ by $h(\theta)$ produces at
most an order-unity change in the log likelihood
~\cite{Lindblom:2008cm},
\begin{equation}
    \Delta \ln \mathcal{L}
    \equiv
    \ln \mathcal{L}(s_0) - \ln \mathcal{L}[h(\theta)]
    \lesssim 1 .
    \label{eq:indistinguishability}
\end{equation}
Within the linear signal approximation (LSA)~\cite{Finn:1992wt}, the corresponding threshold depends on the number of
parameters and the chosen likelihood contour.

The normalized noise-weighted overlap (usually computed for a single detector) is
\begin{equation}
    \mathcal{O}(s_0,h)
    =
    \frac{(s_0|h)}
         {\sqrt{(s_0|s_0)(h|h)}} .
    \label{eq:overlap}
\end{equation}
If the signal and template have comparable power and the template is
normalized to the same SNR, then
\begin{equation}
    \Delta \ln \mathcal{L}
    \approx
    \rho^2 \left[1-\mathcal{O}(s_0,h)\right].
    \label{eq:likelihood-overlap}
\end{equation}

Under the LSA, the
likelihood can be approximated locally by a Gaussian in parameter space,
\begin{equation}
    \ln \mathcal{L}(\theta)
    \approx
    \ln \hat{\mathcal{L}}
    - \tfrac{1}{2}(\theta - \hat{\theta})^{T} F (\theta - \hat{\theta}),
    \label{eq:TGLikelihood}
\end{equation}
where $\hat{\theta}$ is the MLE,
$\hat{\mathcal{L}}$ is the corresponding maximum likelihood, and $F_{ij} =
-\partial_i \partial_j \ln \mathcal{L}|_{\hat{\theta}}$ is the Fisher
information matrix. Under
the LSA, the test statistic
$2[\ln \hat{\mathcal{L}} - \ln \mathcal{L}(\theta_0)]$, evaluated at the true
parameters $\theta_0$, follows a $\chi^{2}$ distribution with $n_p$ degrees of
freedom, where $n_p$ is the dimension of the parameter space.

Assuming the template can perfectly reproduce the signal
($\ln \hat{\mathcal{L}} = 0$) and bounding the deviation from the MLE by the
\emph{mean} of this $\chi^2$ distribution leads directly to the standard
indistinguishability criterion~\cite{Lindblom:2008cm,Flanagan:1997kp,McWilliams:2010eq,Chatziioannou:2017tdw}:
\begin{equation}
    1 - \mathcal{O}(s_0, h(\theta)) \lesssim \frac{n_p}{2\rho^{2}}.
    \label{eq:standard-indistinguishability}
\end{equation}

Both ingredients of the standard criterion are problematic. First, the assumption
$\ln \hat{\mathcal{L}} = 0$ is never strictly met: the best-fit template
differs from the signal by a component orthogonal to the model manifold,
which lowers the maximum likelihood without biasing parameter estimates~\cite{Thompson:2025hhc}.
Second, the mean of $\chi^{2}(n_p)$ is a poorly motivated threshold in more
than one dimension. For a multivariate Gaussian, probability mass concentrates
near the surface of a hypersphere of radius $\sqrt{n_p}$ rather than near its
center. As shown in Fig.~1 of Toubiana \& Gair~\cite{Toubiana:2024car}, the
fraction of probability weight enclosed by the mean-log-likelihood contour
falls from ${\sim}68\%$ at $n_p = 1$ towards ${\sim}50\%$ as $n_p$ grows, so
this threshold discards roughly half of the relevant region in high
dimensions. Thus, satisfying the standard criterion is sufficient but not
necessary for an unbiased recovery.

Toubiana \& Gair
therefore replace the mean by a fixed quantile of the $\chi^{2}$
distribution,
\begin{equation}
    \ln \mathcal{L}(\theta_0)
    \ge
    \ln \hat{\mathcal{L}} - \tfrac{1}{2}\,\mathcal{Q}_{f}(n_p),
    \label{eq:tighter-mismatch}
\end{equation}
where $\mathcal{Q}_{f}(n_p)$ is the $f$~quantile of $\chi^{2}(n_p)$; choosing
$f = 0.9$ guarantees that $90\%$ of the probability weight is enclosed.
Translating this percentile threshold into a bound on the waveform overlap
introduces the fitting factor, which accounts for the residual difference
between the true signal and the best-fit template. This criterion aims to
predict parameter bias without requiring full parameter estimation. Here we assess bias directly from recovered posterior
samples as a complementary approach. Dingo makes repeated parameter-estimation analyses feasible for
our injection campaign, allowing us to test how well the standard mismatch
criterion predicts the measured multivariate bias. The same approach could
be used to assess refined predictive criteria, including that of Toubiana
\& Gair~\cite{Toubiana:2024car}.

\subsection{Mahalanobis Distance}
\label{subsec:Mahalanobis_methods}

To assess multidimensional parameter bias in recovered posteriors, we introduce the squared Mahalanobis distance
\begin{equation}
  D_M^2 = (\theta_0 - \hat{\mu})^{T} \Sigma^{-1} (\theta_0 - \hat{\mu}),
  \label{eq:DM2_applied}
\end{equation}
a multivariate metric that measures the displacement between the true parameters $\theta_0$ and the recovered posterior center $\hat{\mu}$, accounting for the posterior uncertainties and correlations through the covariance matrix $\Sigma$. Previous work used the Kullback--Leibler divergence between multivariate Gaussian approximations to compare posteriors across waveform models while accounting for parameter correlations~\cite{Jan:2020bdz}. Our metric instead compares a single posterior with the true parameters. We apply the metric directly in parameter space rather than data space, taking $\hat\mu$ to be the weighted geometric median of the posterior (Sec.~\ref{subsec:Centraility}) and $\Sigma$ to be the sample covariance of the Dingo posterior samples, weighted by the importance-sampling weights. $\Sigma$ is inverted directly with no shrinkage or regularization; the posterior covariances are well conditioned in both regimes, with condition numbers reported in Appendix~\ref{app:6D_vs_9D}. We refer to the displacement measured by $D_M^2$ as the Mahalanobis bias.

Under the LSA, the posterior covariance approaches the
inverse Fisher matrix~\cite{Finn:1992wt,Cutler:1994ys,Vallisneri:2007ev,Thompson:2025hhc}, so $D_M^2$ is the quadratic form of
Eq.~\eqref{eq:TGLikelihood} with $F\to\Sigma^{-1}$ and the maximum-likelihood
estimate replaced by the posterior center. At leading order, $D_M^2$ is therefore primarily sensitive to the component of the waveform error tangent to the model manifold, $\delta h_\parallel$, rather than to the orthogonal component $\delta h_\perp$~\cite{Cutler:2007mi}; higher-order couplings between the two may weaken this separation in practice.

The same correspondence supplies a theoretical threshold: the percentile criterion of Toubiana \& Gair discussed in Sec.~\ref{subsec:Likelihood_Indistinguishability} translates directly into
\begin{equation}
    D_M^2 \lesssim \mathcal{Q}_{0.9}(n_p).
    \label{eq: D_sq_Bias_theory_short}
\end{equation}

Because the assumptions behind this analytic threshold do not hold exactly in practice, the threshold applied in our analysis is set by an empirical control-set calibration (Sec.~\ref{subsec:Mahalanobis_limitations}), with Eq.~\eqref{eq: D_sq_Bias_theory_short} retained as theoretical motivation.

\subsection{Empirical Calibration and Limitations of the Mahalanobis Distance}
\label{subsec:Mahalanobis_limitations}

The nominal $\chi^2$ interpretation of
Eq.~\eqref{eq: D_sq_Bias_theory_short} relies on the local Gaussian
approximation and need not hold exactly in practice~\cite{Vallisneri:2007ev}:
realistic finite-SNR posteriors are non-Gaussian and carry sampling
artifacts, and we use an \emph{estimated} covariance and the geometric
median in place of the true covariance and MLE. In addition, near a hard
boundary such as equal mass (\mbox{$q=1$}), posterior truncation can shift
the posterior center and alter its covariance~\cite{Tallis_1961_truncated_normal}.
Consequently, even a faithful same-model recovery need not follow the
nominal $\chi^2$ distribution. We therefore establish the operational
threshold empirically using same-model control recoveries, for which
the injected and recovery waveform families are identical.

While the Mahalanobis distance could theoretically be evaluated across the full 15-dimensional parameter space, doing so can dilute its sensitivity to underlying waveform modeling errors. To isolate the metric's sensitivity to waveform systematics, we restrict our calculation to the lower-dimensional subspace of masses, spins, and inclination that primarily governs signal morphology.

In the aligned-spin regime this is a 4D subspace \text{($\ln \mathcal{M}_c$, $\ln q$, $\chi_\mathrm{eff}$, and $\theta_{JN}$)}; for the spin-precessing regime we expand to nine dimensions by incorporating the full Cartesian spin components \text{($\ln \mathcal{M}_c$, $\ln q$, $s_{1x,y,z}$, $s_{2x,y,z}$, and $\theta_{JN}$)}. Working in Cartesian spin components avoids the hard physical boundary at zero magnitude that would otherwise distort the Gaussian geometry assumed by $D_M^2$. We nonetheless report 1D marginal biases in the physical variables, which
are the interpretable quantities for individual-parameter checks; for the
precessing set these also include the effective precession spin
$\chi_p$~\cite{Hannam:2013oca}, which reduces to $a_1\sin\theta_1$ on our
grid because $a_2=0$.
We use logarithmic masses to improve Gaussianity and covariance
conditioning, following standard Fisher-matrix practice~\cite{Cutler:1994ys,Poisson:1995ef}.

We use \texttt{NRHybSur3dq8} and \texttt{NRSur7dq4} as the control
models for the aligned-spin and precessing sets, respectively, and refer to
the phenomenological and effective-one-body recovery models as test models. For each
control injection \(i\), we evaluate the squared Mahalanobis distance of each posterior sample relative to the posterior center,
\begin{equation}
R_{M,i}^{2}(\theta)
=
(\theta-\hat{\mu}_i)^T\Sigma_i^{-1}(\theta-\hat{\mu}_i),
\end{equation}
and calculate its 90th percentile
\(q_{0.90,i}^{\mathrm{ctrl}}\):
\begin{equation}
P_i\!\left[
R_{M,i}^{2}(\theta)
\leq q_{0.90,i}^{\mathrm{ctrl}}
\right]=0.90.
\label{eq:cal_eq}
\end{equation}
Here $P_i$ denotes probability under the importance-weighted posterior of
control injection $i$.

The calibrated threshold \(\eta_{\mathrm{cal}}\) is defined as the
median of these per-injection percentiles:
\begin{equation}
\eta_{\mathrm{cal}}
=
\operatorname{median}_{i}
\left(q_{0.90,i}^{\mathrm{ctrl}}\right).
\end{equation}
A test-model recovery with \(D_M^2>\eta_{\mathrm{cal}}\) is classified
as lying outside the typical 90\%-radius contour of the corresponding
same-model controls. We use a common control-derived radial threshold so that
all test models are evaluated against the same
faithful-recovery reference geometry, rather than against a threshold
that depends on the shape of each test-model posterior. This operational
threshold does not imply a 10\% false-alarm probability
(Appendix~\ref{sec:bias_diagnostics}).

We calibrate $\eta_{\rm cal}$ from the spread of samples within each
control posterior, rather than from the displacement of its center from
the injected parameters. In zero noise, these displacements lack the
variation across noise realizations needed for a frequentist calibration;
they instead serve as a check that faithful recoveries remain below the
threshold.

As a posterior-specific alternative, one could compare
\(D_{M,j}^2(\theta_0)\) with \(q_{0.90,j}^{\rm post}\), the 90th
percentile of the squared Mahalanobis distance of samples from the same recovered
posterior. This more directly tests whether the injected truth lies
within that posterior's 90\% region, but allows model-dependent
changes in posterior geometry to determine the classification threshold;
we therefore retain the control-derived \(\eta_{\rm cal}\) as a common
faithful-recovery reference for comparing waveform models. This choice
has negligible practical impact: using the posterior-specific thresholds
leaves every aligned-spin classification unchanged and changes only three
precessing recoveries, all for \texttt{SEOBNRv5PHM}, from pass to fail.

We estimate uncertainty in $\eta_{\rm cal}$ using 1000 bootstrap
resamples of the control set, and Monte Carlo uncertainty in each
recovery's $D_M^2$ using 500 weighted Bayesian-bootstrap replicates of
its posterior samples. Both procedures yield 95\% intervals;
implementation details are given in Appendix~\ref{app:bootstrap_uncertainty}.

\subsection{Mismatch Computation}
\label{subsec:mismatch_methods}

To compare the indistinguishability criterion of
Sec.~\ref{subsec:Likelihood_Indistinguishability} with the parameter biases
measured in our injection study, we compute the mismatch between each
surrogate signal and the corresponding recovery model. At fixed inclination,
we define the single-detector faithfulness for an injection reference phase $\phi$ and
effective polarization $\kappa$~\cite{Capano:2013raa} as
\begin{equation}
  \mathcal{F}(\phi,\kappa)
  =
  \max_{\phi_T,\kappa_T}
  \mathcal{O}_{\max}
  \!\left[s_0(\phi,\kappa),h(\phi_T,\kappa_T)\right],
\end{equation}
where $\mathcal{O}_{\max}$ is the normalized, noise-weighted overlap
maximized over relative time shifts. We then form the sensitive-volume
faithfulness~\cite{Cotesta:2018fcv,Ossokine:2020kjp},
\begin{equation}
  \mathcal{F}_{\mathrm{SNR}^3}
  =
  \left[
  \frac{\int d\phi\,d\kappa\,
    \rho_{\mathrm{1det}}^3(\phi,\kappa)\mathcal{F}^3(\phi,\kappa)}
       {\int d\phi\,d\kappa\,\rho_{\mathrm{1det}}^3(\phi,\kappa)}
  \right]^{1/3},
\end{equation}
where both integrals span $\phi,\kappa\in[0,2\pi)$. The $\rho_{\mathrm{1det}}^3$
weighting counts each orientation in proportion to its detectable volume and
suppresses nearly silent orientations, for which a normalized overlap is
poorly conditioned. The mismatch reported below is
\begin{equation}
  \mathcal{M}_{\mathrm{SNR}^3}
  =1-\mathcal{F}_{\mathrm{SNR}^3}.
  \label{eq:averaged-mismatch}
\end{equation}
We define an effective single-detector SNR,
\begin{equation}
  \rho_{\mathrm{1det,eff}}^2
  =
  \frac{\int d\phi\,d\kappa\,\rho_{\mathrm{1det}}^3}
       {\int d\phi\,d\kappa\,\rho_{\mathrm{1det}}},
  \label{eq:effective-one-detector-snr}
\end{equation}
so that $n_p/(2\rho_{\mathrm{1det,eff}}^2)$ is the
$\rho_{\mathrm{1det}}^3$-weighted mean indistinguishability threshold. Thus the mismatch and its
threshold use the same detector, PSD, frequency band, and orientation grid.
The network SNRs in Table~\ref{tab:injection_grids} include LIGO Hanford, LIGO Livingston
and Virgo and use the network antenna response. We therefore calculate the
mismatch threshold from $\rho_{\mathrm{1det,eff}}$ rather than those network
SNRs.
We use $n_p=4$ (aligned spin) and $n_p=9$ (precessing), equal to the
dimension of the $D_M^2$ subspace in each case.
This gives tighter thresholds than counting all 11 or 15 waveform
parameters; the corresponding results sections report that alternative.
The orientation integrals use a uniform $8\times8$ grid in $(\phi,\kappa)$.

For aligned-spin systems, we search $\phi_T$ on a 40-point grid over
$[0,2\pi]$ and refine the optimum with Nelder--Mead~\cite{Pompili:2023tna}.
For precessing systems, we additionally optimize a common rotation
$\alpha$ of both in-plane spins about the orbital angular momentum at
$f_{\rm ref}$~\cite{Pratten:2020ceb,Ramos-Buades:2023ehm}, using a
$10\times10$ grid in $(\alpha,\phi_T)$ followed by Nelder--Mead refinement.
Together with the orbital phase, this rotation is a leading-order
post-Newtonian near-symmetry that accommodates differences in the models'
in-plane spin frames. Both searches maximize over $\kappa_T$
analytically~\cite{Capano:2013raa}.

We use the injection study's Dingo frequency-domain waveform generator
(Sec.~\ref{subsec:injection grid}) with $\mathcal{M}_c=35\,M_\odot$,
$f_{\rm start}=15\,\mathrm{Hz}$, $f_{\rm ref}=20\,\mathrm{Hz}$, and
$\Delta f=0.125\,\mathrm{Hz}$. Inner products use the updated Advanced LIGO
design PSD~\cite{T1800044} over $[20,2048]\,\mathrm{Hz}$, with no additional
mode-dependent frequency cut for the aligned-spin higher-mode waveforms
in the primary analysis.

The comparison relates single-detector waveform faithfulness at the
injected intrinsic parameters to displacement within an HLV-network
posterior. The mismatch averages over injection phase and polarization
and maximizes over their template counterparts; $D_M^2$ retains
inclination and marginalizes over the remaining extrinsic parameters.
We use the standard criterion without the revised criterion's best-fit
(fitting-factor) correction~\cite{Toubiana:2024car,Thompson:2025hhc}.

\subsection{Bias Diagnostics}

We assess each injection using the 1D normalized bias, the standard
waveform-mismatch criterion of Eq.~\eqref{eq:standard-indistinguishability},
and the calibrated multivariate threshold $\eta_{\mathrm{cal}}$ of
Sec.~\ref{subsec:Mahalanobis_limitations}. The 1D diagnostic flags a
parameter when its marginal posterior median differs from the injected
value by more than one marginal standard deviation. These diagnostics
use different threshold conventions, so the results compare them at
their adopted thresholds rather than at matched false-alarm probabilities.
Appendix~\ref{app:matched_significance} gives the full definitions,
threshold conventions, and supplementary checks at a common nominal
90\% reference level.

\section{Results}

We present the aligned-spin results in
Sec.~\ref{sec:aligned_spin_higher_mode_models} and then the
spin-precessing results in Sec.~\ref{sec:Spin_Precessing_Models}, where the
additional degrees of freedom provide a stricter test of waveform fidelity.

\subsection{Aligned-Spin Higher-Mode Models}
\label{sec:aligned_spin_higher_mode_models}

We begin with the aligned-spin injection set (Sec.~\ref{subsec:injection grid},
Table~\ref{tab:injection_grids}), comparing \texttt{IMRPhenomXHM} and
\texttt{SEOBNRv5HM} against \texttt{NRHybSur3dq8}, which also serves as the
control model for threshold calibration. All $D_M^2$ values are computed in
the 4D subspace of Sec.~\ref{subsec:Mahalanobis_limitations}.

\subsubsection{Mahalanobis Bias Calibration}
\label{subsec:Mahalanobis_calibration_hm}

To account for departures from the ideal Gaussian approximation,
we calibrate the operational threshold \(\eta_{\rm cal}\) using
the same-model controls. Their within-posterior \(D_M^2\) radii
provide a baseline that incorporates finite posterior sampling,
the inference procedure, and posterior geometry.

\begin{figure}[!htbp]
    \centering
    \includegraphics[width=\columnwidth]{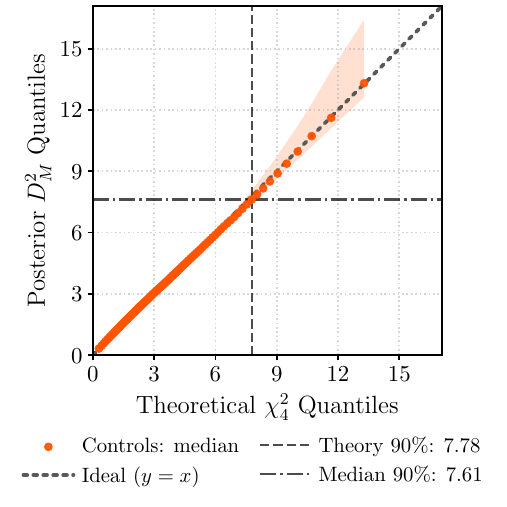}
    \caption{Quantile--quantile (Q--Q) comparison of the within-posterior squared Mahalanobis distance distributions for same-model \texttt{NRHybSur3dq8} control recoveries with the theoretical $\chi^2_4$ distribution. At each cumulative probability, the points show the median posterior-sample $D_M^2$ quantile across the controls, and the shaded band spans the 5th--95th percentiles across controls. The dotted gray diagonal denotes the $\chi^2_4$ expectation. The dashed vertical line marks the theoretical 90th percentile, $\mathcal{Q}_{0.9}(4)=7.78$, while the dash-dotted horizontal line marks the median of the per-posterior 90th-percentile radii, $\eta_{\rm cal}=\AuditAlignedThreshold{}$, which we use as the global reference radius in the aligned-spin analysis.}
    \label{fig:CDF_HM}
\end{figure}

We find an empirical 90th-percentile threshold of $\AuditAlignedThreshold{}$, close to the theoretical $\chi^2_4$ value of $7.78$. The calibration uses 79 of 80 \texttt{NRHybSur3dq8} control injections. Bootstrapping the control set (1000 resamples) yields a 95\% confidence interval of $[7.56,\,7.73]$ for this aligned-spin threshold. Averaged across the control posteriors, 9.7\% of the posterior probability mass lies above the theoretical 90th-percentile threshold, close to the nominal expectation of 10\%.

The within-posterior distances of the controls track the $\chi^2_4$
expectation across the full quantile range (Fig.~\ref{fig:CDF_HM}),
consistent with, though not proof of, an approximately Gaussian radial
profile in the 4D subspace. No retained recovery has a $D_M^2$ value within the bootstrap interval, so varying the threshold across this interval leaves both the exceedance rates and the qualitative model ordering unchanged.

The radial Q--Q comparison does not test whether the control posteriors are
centered on the injected parameters. We therefore examine the control
truth-to-center distances $D_M^2(\theta_0)$ on the same 79 common-grid injections
used for calibration. We classify \mbox{$q=0.125$}, \mbox{$q=1$}, or \mbox{$\theta_{JN}=0$} as a
prior-boundary case. The 48 controls away from these endpoints have median
\mbox{$D_M^2(\theta_0)=0.10$} and maximum $0.74$; the 31 boundary cases have median
$1.62$ and maximum $4.42$. The 90th percentile of the full control
$D_M^2(\theta_0)$ distribution is $\AuditAlignedControlTruthQuantile{}$, and none of
the 79 controls reaches the control-derived radial threshold
\mbox{$\eta_{\rm cal}=\AuditAlignedThreshold{}$}.

\subsubsection{1D Bias}

\begin{figure}[htbp]
    \centering
    \includegraphics[width = \columnwidth]{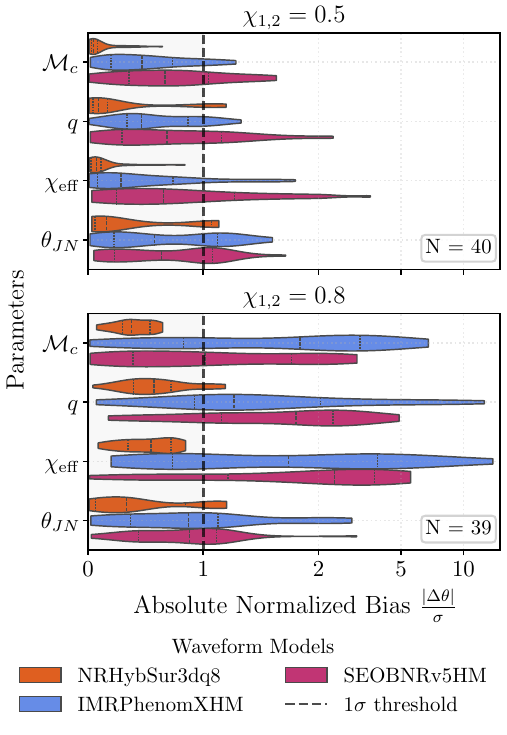}
    \caption{Distributions of absolute normalized parameter bias for aligned-spin higher-mode waveform models. Results are shown for moderate (\mbox{$\chi_{1,2}=0.5$}, top) and high (\mbox{$\chi_{1,2}=0.8$}, bottom) spin magnitudes across four key parameters: chirp mass~$\mathcal{M}_c$, mass ratio~$q$, effective spin~$\chi_{\mathrm{eff}}$, and inclination~$\theta_{JN}$. Violin plots illustrate the bias distributions for \texttt{NRHybSur3dq8} (orange), \texttt{IMRPhenomXHM} (blue), and \texttt{SEOBNRv5HM} (magenta). The vertical dashed black line denotes the $1\sigma$ normalized-bias reference. The horizontal axis uses a symmetric-logarithmic scale, with a linear region below $2\sigma$ and logarithmic scaling above $2\sigma$.}
    \label{fig:1d_bias_aligned_spin_higher_mode}

\end{figure}

Before applying the multivariate diagnostic, we examine 1D marginal posteriors as a traditional baseline. For each model we compute the 1D normalized bias of Eq.~\eqref{eq:1d_bias} for every injection in the grid, across the four parameters of the aligned-spin subspace ($\mathcal{M}_c$, $q$, $\chi_\mathrm{eff}$, $\theta_{JN}$). We retain the injections defined in Sec.~\ref{subsec:PE}, restricted to the
79 configurations retained by all three models so that the three
distributions are compared on identical grid points, and flag a
parameter as biased when its normalized bias exceeds $1\sigma$. The resulting distributions are shown as violin plots in Fig.~\ref{fig:1d_bias_aligned_spin_higher_mode}.

The control model, \texttt{NRHybSur3dq8}, exhibits low bias across both spin grids, with median absolute normalized biases below \(1\sigma\) for all parameters. The small number of values exceeding \(1\sigma\) are concentrated at the prior boundaries in \(q\) and \(\theta_{JN}\), suggesting that they arise from posterior truncation. We find that both \texttt{IMRPhenomXHM} and \texttt{SEOBNRv5HM} exhibit low bias over the parameter grid at \mbox{$\chi_{1,2}=0.5$}, while bias increases substantially at \mbox{$\chi_{1,2}=0.8$}. Median values for both models are below $1\sigma$ in the lower spin grid, with \texttt{IMRPhenomXHM} ranging from \(0.29\sigma\) to \(0.58\sigma\), and \texttt{SEOBNRv5HM} ranging from \(0.64\sigma\) to \(0.69\sigma\). At high spin, median values for all intrinsic parameters are above the $1\sigma$ threshold for both models, while inclination remains below $1\sigma$ for both.

At high spin, the two test models exhibit distinct bias distributions. For \(\chi_{\mathrm{eff}}\), \texttt{SEOBNRv5HM} shows the more persistent offset, with a median bias of \(2.38\sigma\) and 31 of 39 grid points exceeding \(1\sigma\). In contrast, \texttt{IMRPhenomXHM} has a lower median bias of \(1.74\sigma\) but a substantially broader tail, reaching \(13.86\sigma\), compared with \(5.56\sigma\) for \texttt{SEOBNRv5HM}.

\begin{figure}[!htbp]
    \centering    \includegraphics[width=\columnwidth]{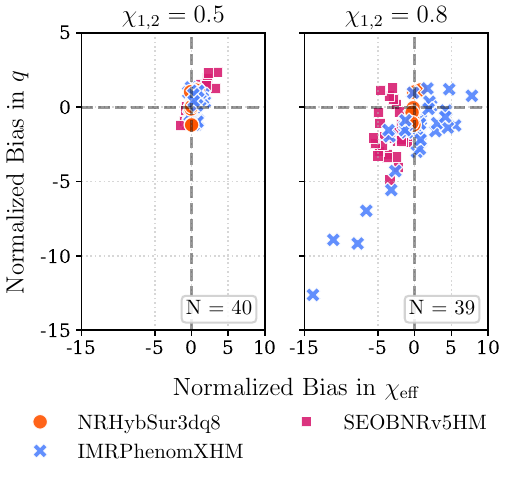}
    \caption{Correlated normalized biases in mass ratio ($\Delta q / \sigma_q$) and effective spin ($\Delta \chi_{\mathrm{eff}} / \sigma_{\chi_{\mathrm{eff}}}$) for aligned-spin models. The scatter plots compare recovery results at moderate \mbox{($\chi_{1,2}=0.5$, left)} and high ($\chi_{1,2}=0.8$, right) spin magnitudes. Data points are colored by waveform model. }
    \label{fig:spin_q_degeneracy_hm}

\end{figure}

To assess whether these 1D shifts reflect the known mass–spin correlation structure of the posterior~\cite{Baird:2012cu, Cutler:1994ys},  we examine joint normalized residuals in $(q,\chi_{\mathrm{eff}})$. Figure~\ref{fig:spin_q_degeneracy_hm} shows residual alignment broadly consistent with motion along this degeneracy direction, though a quantitative comparison against the predicted mass–spin correlation is beyond the scope of this study.

The 1D results above are useful for identifying which individual parameters drift, but they cannot determine whether a recovery exceeds the joint $D_M^2$ threshold. In a correlated posterior, several parameters can each appear only mildly biased in isolation while their combined displacement lies outside the joint high-probability region.

\subsubsection{Mahalanobis Bias}
\label{subsec:Mahalanobis_bias_hm}

\begin{figure*}[htbp]
    \centering
    \includegraphics[width=\textwidth]{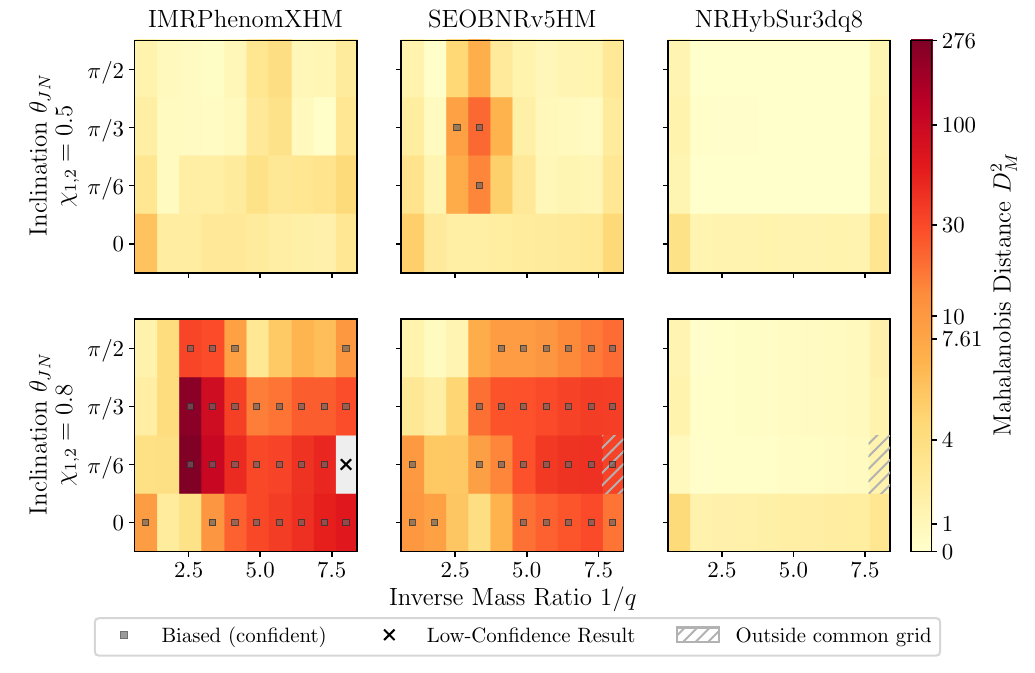}
    \caption{Mahalanobis-distance heatmaps for aligned-spin models across the parameter grid. The top row displays results for moderate spins ($\chi_{1,2}=0.5$), while the bottom row shows high spins ($\chi_{1,2}=0.8$). The \texttt{NRHybSur3dq8} panels show the same-model control comparison, in which \texttt{NRHybSur3dq8} is used for both injection and recovery. This control distribution defines the empirical 90th-percentile threshold $\eta_{\rm cal}=\AuditAlignedThreshold{}$. The remaining panels show recoveries of the \texttt{NRHybSur3dq8} injections with \texttt{IMRPhenomXHM} and \texttt{SEOBNRv5HM}. Each panel maps $D^2_M$ as a function of inverse mass ratio and inclination. Gray squares mark retained recoveries exceeding $\eta_{\rm cal}$. Light-gray cells with an $\mathbf{\times}$ mark recoveries that fail both the effective-sample-size requirement ($n_{\mathrm{eff}}\geq5000$) and the JS clipping-pass criterion. Hatching marks cells retained by the individual model but outside the grid retained by all three models. Colors show \(D_M^2\) using a symmetric-logarithmic normalization, linear below the calibrated threshold \(D_M^2=\AuditAlignedThreshold{}\) and logarithmic above it.}
    \label{fig:maha_bias_threshold}
\end{figure*}

We now apply the calibrated threshold to assess multivariate bias
across the aligned-spin grid. Above-threshold recoveries are rare at $\chi_{1,2}=0.5$ but become the majority at $\chi_{1,2}=0.8$ (Fig.~\ref{fig:maha_bias_threshold}, which
maps $D_M^2$ across the aligned-spin grid and marks recoveries above
$\eta_{\rm cal}$ in each panel).

 At moderate spins \mbox{$(\chi_{1,2}=0.5)$}, both \texttt{IMRPhenomXHM} and \texttt{SEOBNRv5HM} demonstrate substantially smaller biases than in the high-spin case. For \texttt{IMRPhenomXHM}, the median bias is $D^2_M = 2.21$, and no injections lie above the calibrated 90\% threshold. For \texttt{SEOBNRv5HM}, the median bias is $D_M^2 = 2.49$, and 3 of 40 injections (7.5\%) lie above the threshold. At $\chi_{1,2}=0.8$, both models show a large increase in median bias. \texttt{IMRPhenomXHM} reaches a median $D^2_{M}$ of $22.76$ and \texttt{SEOBNRv5HM} rises to $13.58$, both exceeding the threshold. In total, 27 of 39 \texttt{IMRPhenomXHM} injections (69.2\%) and 28 of 40 \texttt{SEOBNRv5HM} injections (70.0\%) exceed the 90\% threshold. One \texttt{IMRPhenomXHM} recovery is excluded because it does not satisfy the effective-sample-size requirement.

The counts above use each model-specific retained grid. For direct
cross-model comparisons, we use the 79 configurations retained by
all three models, on which \texttt{SEOBNRv5HM} has \AuditAlignedEOBCommonFailures{} failures
rather than \AuditAlignedEOBFullFailures{}.

At high spin, the \texttt{SEOBNRv5HM} results exhibit a broad increase in $D_M^2$ toward lower mass ratio, accompanied by generally narrower and more negatively shifted $\chi_{\mathrm{eff}}$ posteriors. The trend is not strictly monotonic, particularly at the smallest mass ratio, and the offsets in the other intrinsic parameters show less systematic dependence on $q$. In contrast, \texttt{IMRPhenomXHM} displays substantially greater variation across the mass-ratio grid, including pronounced localized increases near \mbox{$q=0.3$--$0.39$} and changes in the direction of the marginal parameter shifts.

Although the two models exceed the calibrated threshold at nearly identical overall rates, their upper tails differ. For \texttt{IMRPhenomXHM}, the 90th percentile reaches \mbox{$D_M^2=68.55$}, with two injections exceeding $200$ and a maximum of $275.18$ at $q=0.39$. By comparison, \texttt{SEOBNRv5HM} has a 90th percentile of $34.87$ and a maximum of $41.81$. Thus, unequal-mass systems account for most above-threshold recoveries in both models, but \texttt{SEOBNRv5HM} shows a broader progression toward larger bias at low $q$, whereas \texttt{IMRPhenomXHM} produces greater non-monotonic variation and the most extreme localized recovery failures.

To test how omitted modes affect the aligned-spin bias, we repeated
\RMN{} recoveries with each \texttt{NRHybSur3dq8} injection restricted to the
modes present in the template. The sample included \RMNSixty{} recoveries at
$\theta_{JN}=\pi/3$ and \RMNNinety{} at $\pi/2$, where omitted modes
contribute most to the mismatch. Of the \RMNAbove{} recoveries initially
above $\eta_{\rm cal}$, \RMNAboveStay{} remained above it, and all
\RMNBelow{} below remained below. The exception was a face-on \RMFlipModel{}
recovery at $1/q=\RMFlipInvQ$, for which $D_M^2$ fell from \RMFlipDFull{} to
\RMFlipDRestricted{}, just below $\eta_{\rm cal}=\AuditAlignedThreshold$.
Holding the full-mode covariance fixed gave $D_M^2=\RMFlipDFixed$,
preserving the original classification. \RMNLowESSWordCap{} pairs failed the
effective-sample-size requirement in at least one run. The median absolute
change in $D_M^2$ was \RMMedAbsChangeXHM\% for \texttt{IMRPhenomXHM} and
\RMMedAbsChangeEOB\% for \texttt{SEOBNRv5HM}. Even face-on, where only the
weak $\ell=4$, $m=2$ mode contributes to the removed signal, $D_M^2$
decreased by \RMFaceOnDropMinXHM--\RMFaceOnDropMaxXHM\% in all
\RMNFaceOnXHMWord{} \texttt{IMRPhenomXHM} recoveries. A change of this size
is possible because $D_M^2$ responds at first order to a small shift along
the posterior center's existing offset from the injection.

To compare the change in parameter bias with the improvement in
waveform fit, we estimate the squared network SNR of the residual from
$-2\ln\mathcal{L}$ at the highest-likelihood Dingo sample in each zero-noise
recovery. For the edge-on \texttt{IMRPhenomXHM} recovery at $1/q=8$ and
$\chi_{1,2}=0.8$, the omitted modes account for more than half of the
waveform mismatch. Removing them reduced the squared residual SNR from
\RMExResFull{} to \RMExResRestricted{}, a drop of \RMExDeltaLnL{} compared
with the removed modes' squared SNR of \RMExRemoved{}. Over the same pair of
runs, $D_M^2$ fell only from \RMExDFull{} to \RMExDRestricted{}. With the
full-mode covariance held fixed, it fell to \RMExDFixed{}, showing that the
covariance change masked most of the shift toward the injection.

Across all \RMN{} pairs, the decrease in squared residual SNR tracked
the removed modes' squared SNR, with Pearson correlations of
\RMLnLCorrXHM{} for \texttt{IMRPhenomXHM} and \RMLnLCorrEOB{} for
\texttt{SEOBNRv5HM}. Their ratio is one if the removed signal adds
orthogonally to the existing residual and cannot be absorbed by refitting.
For \texttt{SEOBNRv5HM}, the median ratio was \RMLnLRatioEOB{}, and the
median absolute change in fixed-covariance $D_M^2$ was
\RMFixMedInclEOB\%.\footnote{The ratios and the fixed-covariance changes
quoted for inclined recoveries use pairs in which both runs pass the
effective-sample-size requirement and the removed modes' squared network
SNR exceeds one. Below this scale, finite-sampling uncertainty in the
likelihood maxima can dominate the ratio.} Among those recoveries initially
above $\eta_{\rm cal}$, the largest change was \RMFixMaxInclAboveEOB\%. For
\texttt{IMRPhenomXHM}, the median ratio was \RMLnLRatioXHM{} overall and
\RMLnLRatioPiSixXHM{} at $\theta_{JN}=\pi/6$, consistent with partial
absorption at that inclination. There, the fixed-covariance $D_M^2$ fell by
a median of \RMPiSixFixMed\%, compared with a median absolute change of
\RMFaceOnFixMedXHM\% face-on. Edge-on, the fixed-covariance changes ranged
from $\RMNinetyFixMin\%$ to $\RMNinetyFixMax\%$. The omitted modes can
therefore shift the \texttt{IMRPhenomXHM} posterior center toward or away
from the injection, even though no \texttt{IMRPhenomXHM} recovery changed
classification.

Across the full aligned-spin grid, we split each template's
orientation-averaged H1 mismatch of Eq.~\eqref{eq:averaged-mismatch} into
shared- and omitted-mode contributions. For \texttt{IMRPhenomXHM}, the
Spearman correlation of $D_M^2$ with $2\rho_{\mathrm{1det,eff}}^2\mathcal{M}_{\mathrm{SNR}^3}$
was \RMGridCorrSharedXHM{} for the shared contribution and
\RMGridCorrMissingXHM{} for the omitted contribution. The corresponding
values for \texttt{SEOBNRv5HM} were \RMGridCorrSharedEOB{} and
\RMGridCorrMissingEOB{}. Together with the restricted-mode recoveries, these
correlations suggest that errors in the shared modes dominate the
aligned-spin bias across this grid.

As an independent check that the large distances are not artifacts of the
Dingo inference procedure, we reanalyzed five above-threshold aligned-spin
recoveries with Bilby and the \textsc{dynesty} nested sampler~\cite{Ashton:2018jfp,Speagle:2019ivv}.
For the two \texttt{IMRPhenomXHM} cases, the Dingo/Bilby values were
$D_M^2=275.18/250.71$ and $236.40/226.60$; for the three
\texttt{SEOBNRv5HM} cases, the corresponding pairs were $13.81/13.08$,
$8.48/7.86$, and $19.93/19.18$. The two \texttt{IMRPhenomXHM} injections
both have $\chi_{1,2}=0.8$ and $1/q\simeq2.56$, with
$\theta_{JN}=\pi/6$ and $\pi/3$ in the order listed. The three
\texttt{SEOBNRv5HM} injections all have $\chi_{1,2}=0.5$; their
$(1/q,\theta_{JN})$ pairs are approximately $(3.33,\pi/6)$,
$(2.56,\pi/3)$, and $(3.33,\pi/3)$ in the order listed.
The small differences are consistent with
finite-sampling and sampler-to-sampler variation in the estimated posterior
center and covariance. All five Bilby analyses preserve the above-threshold
classification, and no 1D marginal has a JS divergence greater
than $0.002$ nats, making the Dingo and Bilby posteriors indistinguishable under
the criterion of Appendix~\ref{app:weight_clipping}.

The per-recovery bootstrap gives a separate Monte Carlo check: on the
79-injection common grid (237 recoveries across the three models), none of
the 95\% $D_M^2$ intervals contains $\eta_{\rm cal}=\AuditAlignedThreshold{}$.

Ursell et al.~\cite{Ursell:2025ufb} showed that omitting
low-frequency higher-multipole content through a late start in
time-domain waveform models can bias parameter estimation.
Motivated by this work, we regenerated \texttt{NRHybSur3dq8}
injections starting at 10 Hz and reweighted existing proposal
samples for selected high-spin ($\chi_{1,2}=0.8$) aligned
configurations, using recovery starts of
10 and 20 Hz while retaining a likelihood cutoff of 20 Hz.
Among recoveries meeting the effective-sample-size requirement
at both recovery starts, the largest relative changes in $D_M^2$,
relative to the 20 Hz recovery, were approximately 0.44\% for
\texttt{IMRPhenomXHM}, 10.07\% for \texttt{SEOBNRv5HM}, and
79.40\% for the \texttt{NRHybSur3dq8} controls, with no changes
in bias classification. The largest control change corresponds
to $D_M^2=0.153\rightarrow0.275$, well below the classification
threshold. A systematic investigation of waveform-start effects
on posterior geometry and $D_M^2$ is beyond the scope of this
paper and is left for separate work.

\subsubsection{Mismatch Versus Mahalanobis Bias}
\label{subsec:mismatch_vs_maha_hm}

We now compare Mahalanobis bias with the standard indistinguishability
criterion of Eq.~\eqref{eq:standard-indistinguishability}, evaluated using
the SNR$^3$ sensitive-volume mismatch \(\mathcal{M}_{\mathrm{SNR}^3}\),
which is not directly commensurate with $D_M^2$
(Sec.~\ref{subsec:mismatch_methods}); the two thresholds are also not at
matched significance levels (Appendix~\ref{sec:bias_diagnostics}).

\begin{figure*}[htbp]
    \centering
    \includegraphics[width=\textwidth]{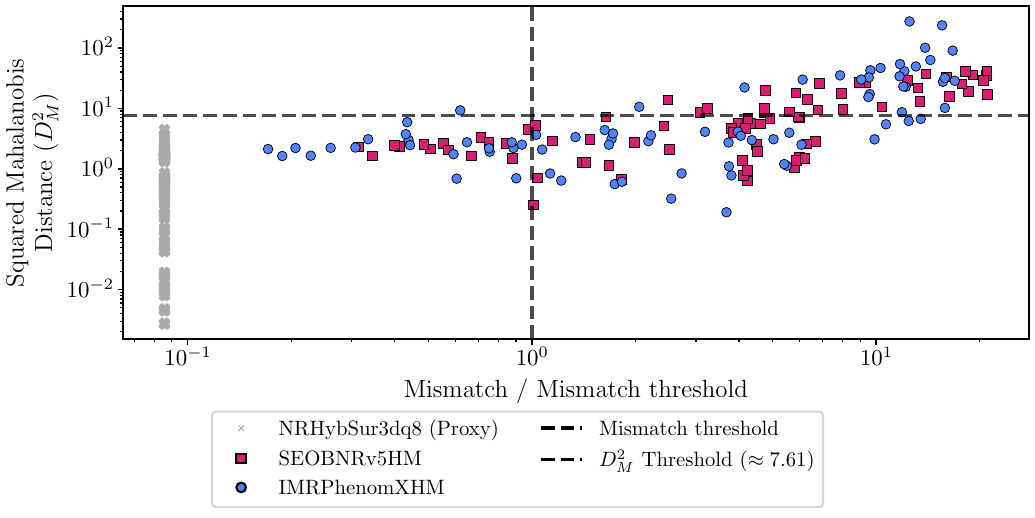}
    \caption{
    Squared Mahalanobis distance ($D_M^2$) versus the SNR$^3$ sensitive-volume waveform mismatch normalized by its injection threshold for aligned-spin injections. Blue circles show \texttt{IMRPhenomXHM}, magenta squares \texttt{SEOBNRv5HM}. \texttt{NRHybSur3dq8} same-model control injections (gray crosses) are stacked at left at a numerical floor; the mismatch is not meaningful for same-model recoveries. The vertical dashed line at unity marks the standard mismatch threshold, while the horizontal dashed line marks the calibrated 90th-percentile \(D_M^2\) threshold, \(\eta_{\rm cal}\approx\AuditAlignedThreshold{}\).
    }
    \label{fig:mismatch_and_bias_HM}
\end{figure*}

Figure~\ref{fig:mismatch_and_bias_HM} shows $D_M^2$ versus the SNR$^3$
sensitive-volume mismatch normalized by its indistinguishability threshold
\(\mathcal{M}_{\mathrm{SNR}^3}/[n_p/(2\rho_{\mathrm{1det,eff}}^2)]\) for the
retained test-model injections. Points to the right of the vertical dashed
line but below the horizontal dashed line fail the mismatch criterion while
remaining below the calibrated Mahalanobis threshold. Quantitatively, 67 of 123 mismatch-failing recoveries (54.5\%) remain below
$\eta_{\rm cal}=\AuditAlignedThreshold{}$. The full pass/fail counts are given in
Table~\ref{tab:mismatch_mahalanobis_contingency}. One
\texttt{IMRPhenomXHM} recovery passes the mismatch criterion while exceeding
$\eta_{\rm cal}$; none of the \texttt{SEOBNRv5HM} recoveries do.

Using the full waveform dimension $n_p=11$ instead of $n_p=4$ reduces
mismatch failures from 58 to 42 for \texttt{IMRPhenomXHM} and from 65 to 51
for \texttt{SEOBNRv5HM}; 17 and 22 of those failures, respectively, still
pass the $D_M^2$ criterion, while two and one mismatch-passing recoveries,
respectively, still fail it.

\begin{table*}[htbp]
\centering
\caption{Contingency counts for the SNR$^3$ sensitive-volume mismatch criterion and the
control-derived $D_M^2$ threshold on the common grids (79 aligned-spin
and 87 precessing injections per model). Mismatch passes when
$\mathcal{M}_{\mathrm{SNR}^3}\leq n_p/(2\rho_{\mathrm{1det,eff}}^2)$, with
$\rho_{\mathrm{1det,eff}}$ from Eq.~\eqref{eq:effective-one-detector-snr}; $D_M^2$ passes
when it is at or below $\eta_{\rm cal}=\AuditAlignedThreshold{}$ (aligned spin) or \AuditPrecessingThreshold{}
(precessing). Same-model controls are omitted because they do not define a
test-model mismatch.}
\label{tab:mismatch_mahalanobis_contingency}
\begin{tabular}{@{}lcccc@{}}
\toprule
& \multicolumn{2}{c}{Mismatch pass} & \multicolumn{2}{c}{Mismatch fail} \\
\cmidrule(lr){2-3}\cmidrule(l){4-5}
Recovery model & $D_M^2$ pass & $D_M^2$ fail & $D_M^2$ pass & $D_M^2$ fail \\
\midrule
\texttt{IMRPhenomXHM} & 20 & 1 & 32 & 26 \\
\texttt{SEOBNRv5HM} & 14 & 0 & 35 & 30 \\
\texttt{IMRPhenomXPHM} & 19 & 8 & 19 & 41 \\
\texttt{SEOBNRv5PHM} & 54 & 1 & 23 & 9 \\
\bottomrule
\end{tabular}
\end{table*}

The prevalence of this high-mismatch/low-bias population depends
strongly on aligned spin. At \(\chi_{1,2}=0.5\), 48 of 51 mismatch-failing recoveries (94.1\%) remain below the Mahalanobis threshold, compared with only 19 of 72 (26.4\%) at \(\chi_{1,2}=0.8\). The two diagnostics therefore agree much more closely for the higher-spin systems.

\subsection{Spin-Precessing Models}
\label{sec:Spin_Precessing_Models}

We now extend the analysis to spin-precessing systems. The in-plane spin components add intrinsic degrees of freedom that drive orbital precession and modulate the signal morphology, providing a more stringent test of waveform fidelity: modeling errors in the precession sector can couple across the parameter space rather than remain confined to the spin sector. This section asks whether the model ordering and bias structure seen in the aligned-spin analysis carry over once these degrees of freedom are turned on.

\subsubsection{Mahalanobis Bias Calibration}
\label{subsec:Mahalanobis_calibration_precessing}

Following the procedure established in Sec.~\ref{subsec:Mahalanobis_calibration_hm}, we perform a calibration in the 9D precessing subspace (Sec.~\ref{subsec:Mahalanobis_limitations}) using \texttt{NRSur7dq4} control injections, with signal and template drawn from the same model. The calibration uses the 87 control injections retained by all three
precessing models, so that the threshold is calibrated on the same grid points
used for the cross-model comparisons. The calibrated 90th-percentile threshold
is $\eta_\mathrm{cal} = \AuditPrecessingThreshold{}$ with a bootstrap 95\% confidence interval of
$[17.15, 17.67]$. Calibrating instead on all 119 retained \texttt{NRSur7dq4}
controls gives $\eta_\mathrm{cal} = 17.61$, within the bootstrap interval, so
the restriction to the common grid does not materially affect the threshold.

For the 87 common-grid controls, we also compare truth-to-center distances
by whether \mbox{$q=1$} or \mbox{$\theta_{JN}=0$}, the prior endpoints among the varying
coordinates used in the 9D diagnostic. The 51 controls away from these
endpoints have median \mbox{$D_M^2(\theta_0)=0.67$} and maximum $3.11$; the 36
boundary cases have median $4.78$ and maximum $9.18$. The 90th percentile of
the full control $D_M^2(\theta_0)$ distribution is
$\AuditPrecessingControlTruthQuantile{}$, and none of the
\AuditPrecessingCommon{} controls reaches the control-derived radial threshold
$\eta_{\rm cal}=\AuditPrecessingThreshold{}$. Every precessing
injection fixes \mbox{$a_2=0$}, so this split cannot isolate the effect of that
shared spin-magnitude endpoint.

\begin{figure}[!htbp]
    \centering
    \includegraphics[width=\columnwidth]{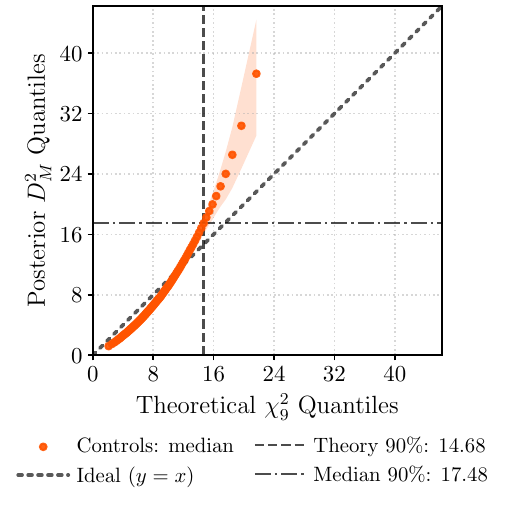}
    \caption{Quantile--quantile (Q--Q) comparison of the within-posterior squared Mahalanobis distance distributions for the 87 same-model \texttt{NRSur7dq4} control recoveries used in the 9D precessing-spin calibration with the theoretical $\chi^2_9$ distribution. The systematic departure from the identity line (dotted gray diagonal), particularly in the upper tail, indicates that the control posteriors are not fully described by a 9D multivariate Gaussian.}
    \label{fig:QQ_P}

\end{figure}

The calibrated 9D threshold is above the theoretical $\chi^2_9$ value of 14.68, and the theoretical value is not contained within the bootstrap region. Averaged across the control posteriors, 14.8\% of the posterior probability mass lies above the theoretical 90th-percentile threshold. This disagreement is visible in Fig.~\ref{fig:QQ_P} and indicates that the precessing control posteriors are not well described by a 9D multivariate Gaussian. One plausible contributor is the Cartesian-spin parameterization at the injected value \mbox{\(a_2=0\)}: although the secondary-spin components remain sampled during inference, they are weakly identifiable near zero spin and can produce non-Gaussian posterior geometry. Repeating the calibration in the reduced 6D subspace \((\ln\mathcal{M}_c,\ln q,s_{1x},s_{1y},s_{1z},\theta_{JN})\) moves the empirical 90th-percentile threshold to 11.59, closer to the corresponding \(\chi^2_6\) threshold of 10.64. We retain the full 9D formulation as the primary diagnostic, as it is the natural choice for grids in which $a_2 \neq 0$ contributes genuine information.

\subsubsection{1D Bias}

\begin{figure}[htbp]
    \centering
    \includegraphics[width=\columnwidth]{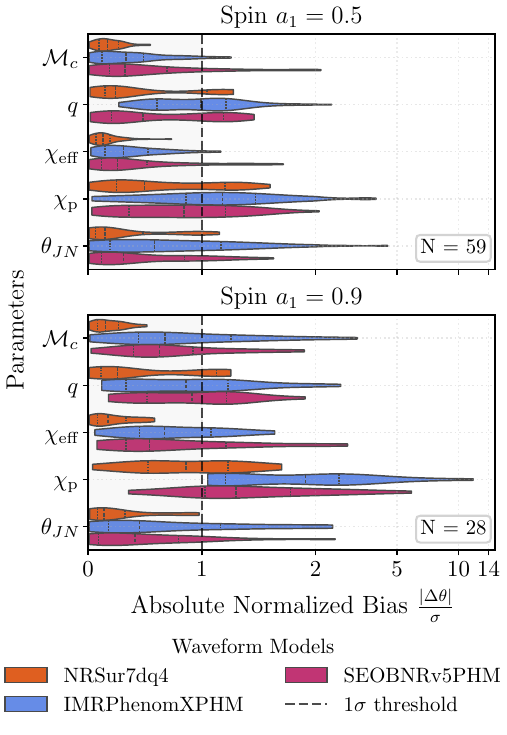}
    \caption{Distributions of absolute normalized parameter bias for precessing waveform models. The two panels compare results for moderate ($a_1=0.5$, top) and high ($a_1=0.9$, bottom) spin magnitudes across five key parameters: chirp mass ($\mathcal{M}_c$), mass ratio ($q$), effective spin ($\chi_{\mathrm{eff}}$), precessing spin ($\chi_p$), and inclination ($\theta_{JN}$). Violin plots show the distributions for \texttt{NRSur7dq4} (orange), \texttt{IMRPhenomXPHM} (blue), and \texttt{SEOBNRv5PHM} (magenta). The vertical dashed line denotes the $1\sigma$ normalized-bias reference. The horizontal axis uses a symmetric-logarithmic scale, with a linear region below $2\sigma$ and logarithmic scaling above $2\sigma$. Distributions use the \AuditPrecessingCommon{} configurations retained by all three models after the sampling-quality cut (\the\numexpr\AuditPrecessingCommon-\AuditPrecessingHighSpin\relax{} at $a_1=0.5$ and \AuditPrecessingHighSpin{} at $a_1=0.9$).}
    \label{fig:1d_bias_precessing}
\end{figure}

As in the aligned-spin case, we analyze 1D marginals as an initial diagnostic before moving to joint metrics. Figure~\ref{fig:1d_bias_precessing} shows a clear hierarchy among the
models. Across both spin grids, the control model
\texttt{NRSur7dq4} exhibits low central bias, with median absolute
normalized biases below \(1\sigma\) for all parameters. Its
\(>1\sigma\) tails are strongly associated with parameter boundaries.
All such values in \(q\) occur for equal-mass injections at the upper
boundary \(q=1\), while all those in \(\theta_{JN}\) occur at the lower
boundary \(\theta_{JN}=0\). Similarly, 24 of the 32 \(\chi_p\)
exceedances arise for nonprecessing injections at the lower boundary
\(\chi_p=0\); the remaining eight all occur in equal-mass systems.

At \mbox{\(a_1=0.5\)}, \texttt{IMRPhenomXPHM} is already most strongly affected in $\chi_p$ and $q$, with median biases of $1.18\sigma$ and $0.99\sigma$, respectively;
the corresponding values for \texttt{SEOBNRv5PHM} are $0.84\sigma$ and $0.48\sigma$.

At \mbox{\(a_1=0.9\)}, $\chi_p$ becomes the clearest source of 1D bias, with median values of $1.93\sigma$ for
\texttt{IMRPhenomXPHM}, $1.30\sigma$ for \texttt{SEOBNRv5PHM}, and
$0.86\sigma$ for \texttt{NRSur7dq4}. The $q$ distributions are also broad
for the two test models, with medians near $0.9\sigma$, compared
with $0.26\sigma$ for \texttt{NRSur7dq4}. Thus,
the same-model \texttt{NRSur7dq4} controls retain the smallest median normalized offsets, although their $q$ and $\chi_p$ distributions still
contain configurations beyond the $1\sigma$ reference.

An important caveat, which applies to these distributions and to all
precessing comparisons below, is that they are evaluated on the intersection of injections that pass the sampling-quality cut
for all three models. At \mbox{\(a_1=0.9\)}, this leaves only \AuditPrecessingHighSpin{} of 64
injections (\(\AuditPrecessingHighSpinPercent\%\)); see Appendix~\ref{app:sampling_efficiency}.
The filtering preferentially removes asymmetric systems: only
\AuditPrecessingHighSpinLowQ{} of the 32 injections with \mbox{\(q\leq1/3\)}
are retained, compared with \AuditPrecessingHighSpinHighQ{} of the 32
with \mbox{\(q\geq1/2\)}. Tilted configurations are also retained at a lower
rate than nonprecessing configurations. The high-spin results therefore
represent a selected subset of the original grid, weighted toward
configurations for which all three models produce reliable posterior
samples, and the resulting fractions should not be read as rates for the
full grid.

\subsubsection{Mahalanobis Bias}

\label{subsec:global_performance}

\begin{figure*}[htbp]
    \centering
    \includegraphics[width=\textwidth]{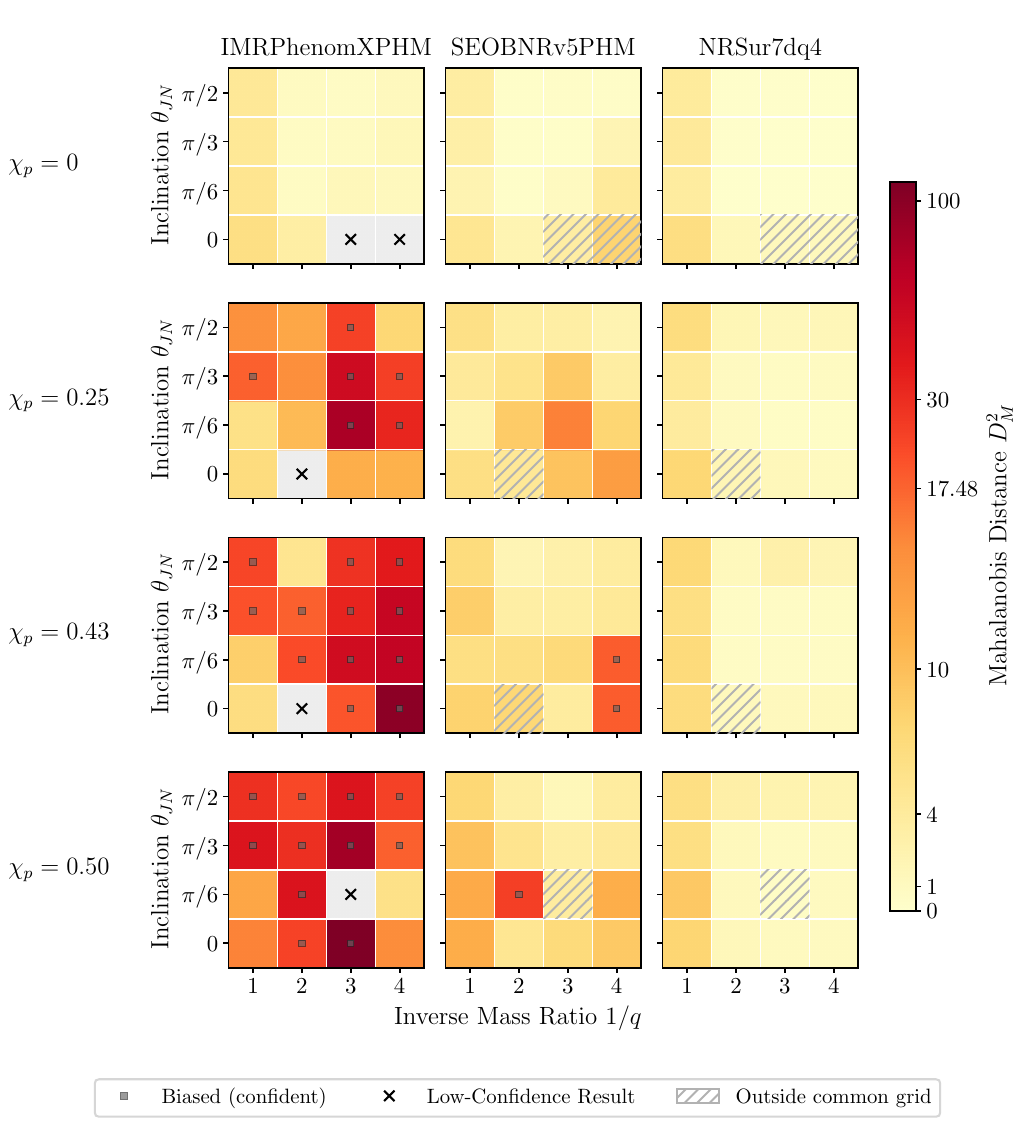}
    \caption{Precessing-grid squared Mahalanobis distance at $a_1=0.5$. Rows give the injected precession parameter $\chi_p=a_1\sin\theta_1$; columns give the recovery model. Each panel resolves the four inclinations and four inverse mass ratios. The colorbar is normalized using retained $a_1=0.5$ recoveries, with a linear region through the calibrated threshold $\eta_{\rm cal}=\AuditPrecessingThreshold{}$ and logarithmic scaling above it. Gray squares mark retained recoveries above this threshold. A black $\times$ on a light-gray cell marks a recovery excluded by the sampling-quality cut. Hatching marks a cell retained by the displayed model but absent from the common grid. The common grid contains 59 of 64 configurations.}
    \label{fig:precessing_map_a1_05}
\end{figure*}

\begin{figure*}[htbp]
    \centering
    \includegraphics[width=\textwidth]{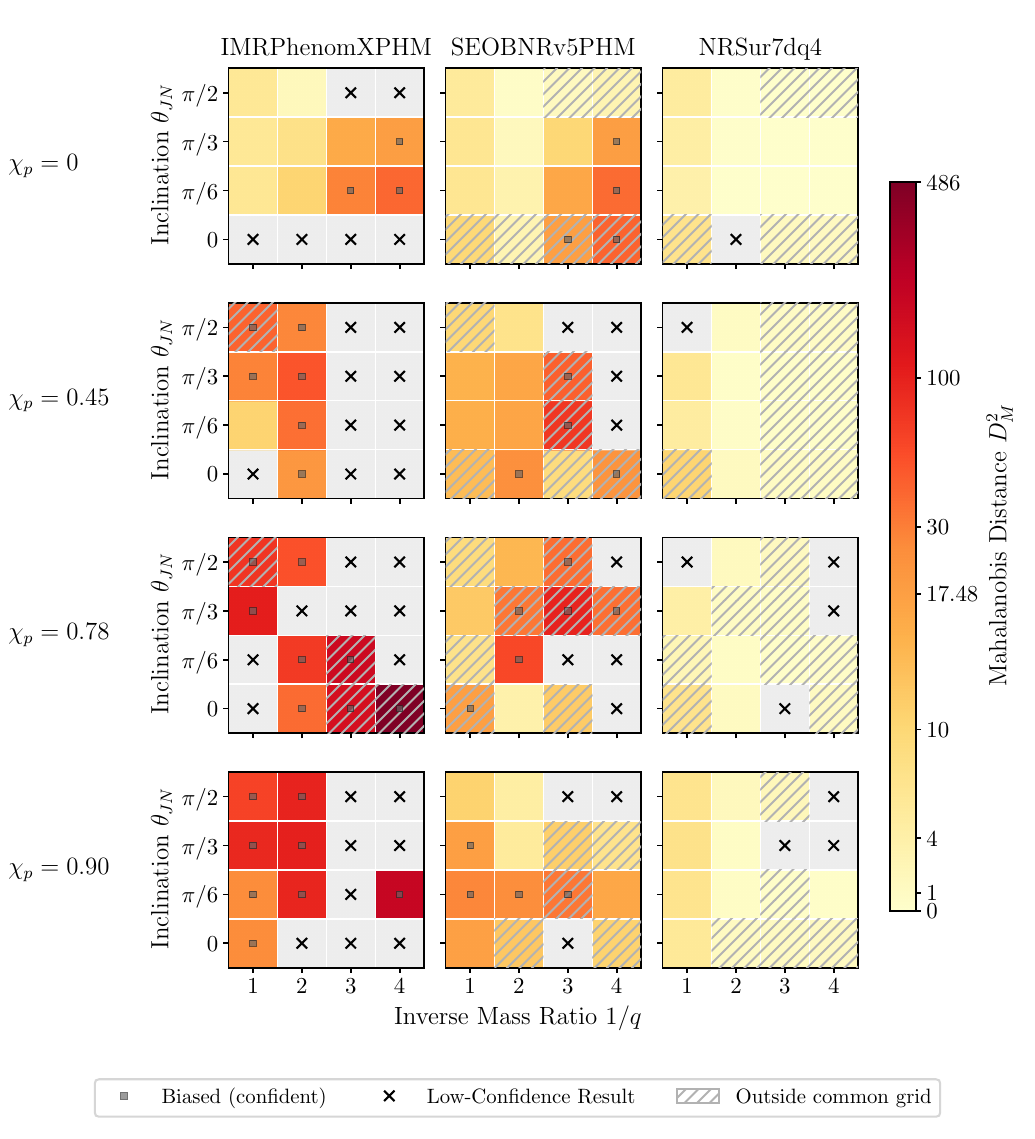}
    \caption{Precessing-grid squared Mahalanobis distance at $a_1=0.9$, with the same axes, color scheme, threshold, and markers as Fig.~\ref{fig:precessing_map_a1_05}. Its colorbar is normalized independently using retained $a_1=0.9$ recoveries. The high-spin grid has 28 of 64 configurations retained by all three models. Light-gray cells show model-specific exclusions; hatching identifies recoveries retained by the displayed model but excluded from the common grid.}
    \label{fig:precessing_map_a1_09}
\end{figure*}

We now apply the calibrated 9D threshold to assess multivariate bias across the precessing grid. Figures~\ref{fig:precessing_map_a1_05} and~\ref{fig:precessing_map_a1_09} map the 9D $D_M^2$ across the parameter grid at \mbox{$a_1=0.5$} and $a_1=0.9$, respectively, marking above-threshold recoveries and cells excluded by the sampling-quality cut.

\begin{figure}[!htbp]
    \centering
    \includegraphics[width=\columnwidth]{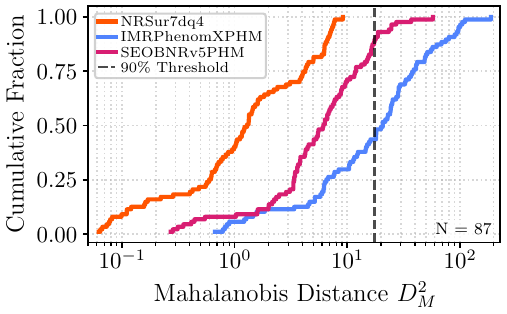}
    \caption{Cumulative distribution function (CDF) of the squared Mahalanobis distance $D_M^2$ for the two precessing test models (\texttt{IMRPhenomXPHM}, \texttt{SEOBNRv5PHM}) and the same-model \texttt{NRSur7dq4} control. The vertical dashed line represents the calibrated 90th-percentile threshold \mbox{$\eta_\mathrm{cal} = \AuditPrecessingThreshold{}$.}}
    \label{fig:precessing_maha_cdf_comparison}
\end{figure}

Figure~\ref{fig:precessing_maha_cdf_comparison} shows the cumulative distribution of $D_M^2$ for the two test models, \texttt{IMRPhenomXPHM} and \texttt{SEOBNRv5PHM}, alongside the same-model \texttt{NRSur7dq4} control distribution. The vertical line marks the calibrated threshold \mbox{$\eta_\mathrm{cal}=\AuditPrecessingThreshold{}$} (Sec.~\ref{subsec:Mahalanobis_calibration_precessing}). Against this baseline, \texttt{SEOBNRv5PHM} exceeds the threshold for \AuditPrecessingEOBFailures{} of \AuditPrecessingCommon{} injections (\AuditPrecessingEOBFailurePercent\%) and \texttt{IMRPhenomXPHM} for \AuditPrecessingXPHMFailures{} of \AuditPrecessingCommon{} injections (\AuditPrecessingXPHMFailurePercent\%). These fractions apply to the common grid rather than the full injection grid (Appendix~\ref{app:sampling_efficiency}).

The separation is already pronounced at moderate primary spin: among the
59 common-grid configurations with $a_1=0.5$, \texttt{IMRPhenomXPHM}
exceeds the calibrated threshold in 29 cases (49.2\%), compared with three
cases (5.1\%) for \texttt{SEOBNRv5PHM}. Thus, the difference between the
models is present within the surrogate's calibrated spin range.

As an independent check of large-bias outliers in the precessing grid, we
repeated parameter estimation for two selected \texttt{IMRPhenomXPHM}
recoveries with Bilby and the \textsc{dynesty} nested
sampler~\cite{Ashton:2018jfp,Speagle:2019ivv}. The checked configurations were
$(a_1,q,\theta_{JN},\theta_1)=(0.5,1/3,0,\pi/2)$ and
$(0.9,1/4,\pi/6,\pi/2)$. After matching the likelihood normalization,
priors, and spin conventions, both comparisons reproduce the
above-threshold bias classification and show broadly similar posterior
marginals. A corresponding \texttt{SEOBNRv5PHM} analysis at
$(a_1,q,\theta_{JN},\theta_1)=(0.9,1/2,\pi/6,\pi/3)$ also preserves the
above-threshold classification, although residual differences in posterior
covariance remain. These checks support the robustness of the large-bias
classifications for the tested outliers.

On this common grid, three of the 261 per-recovery 95\% Monte Carlo
intervals for $D_M^2$ contain \mbox{$\eta_{\rm cal}=\AuditPrecessingThreshold{}$}: one
\texttt{IMRPhenomXPHM}, two \texttt{SEOBNRv5PHM}, and no
\texttt{NRSur7dq4} controls. Table~\ref{tab:precessing_mc_threshold}
identifies these near-threshold recoveries and gives their intervals.

\begin{table}[htbp]
\centering
\caption{Precessing recoveries on the common grid whose per-recovery
95\% weighted-bootstrap Monte Carlo interval for $D_M^2$ contains the
fixed calibrated threshold $\eta_{\rm cal}=\AuditPrecessingThreshold{}$. Intervals are the
2.5th--97.5th percentile ranges from 500 replicates.}
\label{tab:precessing_mc_threshold}
\resizebox{\columnwidth}{!}{%
\begin{tabular}{@{}lccccc@{}}
\toprule
Recovery model & $a_1$ & $\theta_1$ & $\theta_{JN}$ & $q$ & $D_M^2$ [95\% MC interval] \\
\midrule
\texttt{IMRPhenomXPHM} & 0.9 & $0$ & $\frac{\pi}{3}$ & $\frac{1}{4}$ & $18.07\ [17.38,18.64]$ \\
\texttt{SEOBNRv5PHM} & 0.9 & $\frac{\pi}{2}$ & $0$ & $1$ & $17.33\ [16.95,17.69]$ \\
\texttt{SEOBNRv5PHM} & 0.9 & $\frac{\pi}{2}$ & $\frac{\pi}{3}$ & $1$ & $17.54\ [17.04,18.05]$ \\
\bottomrule
\end{tabular}%
}
\end{table}

\subsubsection{Sensitivity to Precession and Spin Magnitude}
\label{subsec:precession_sensitivity}

As $a_1$ increases from $0.5$ to $0.9$, the bias of both test models grows: the median $D_M^2$ rises from
$15.64$ at \mbox{$a_1=0.5$} to $28.56$ at \mbox{$a_1=0.9$} for
\texttt{IMRPhenomXPHM}, and from $4.29$ to $14.68$ for
\texttt{SEOBNRv5PHM}. In contrast, the \texttt{NRSur7dq4} control median is nearly unchanged, decreasing slightly from $1.34$ to $1.13$. These medians are based on 59 retained configurations at \mbox{$a_1=0.5$} and 28 at \mbox{$a_1=0.9$}; therefore, the small decrease in the control median may reflect differences in the composition of the retained subsets rather than an improvement in the control recovery.

The maps in Figs.~\ref{fig:precessing_map_a1_05} and~\ref{fig:precessing_map_a1_09} separate tilt, inclination, and mass ratio without averaging over any of them. They show the growth of above-threshold \texttt{IMRPhenomXPHM} recoveries as spin and tilt increase, alongside the loss of common-grid coverage in the high-spin, asymmetric region. At $a_1=0.9$ and tilt $\geq\pi/3$, only 1 of 16 configurations with
$q\leq1/3$ survives the sampling-quality cut for all three models, compared with 11 of 16
at $q\geq1/2$.

\begin{figure}[!htbp]
    \centering
    \includegraphics[width=\columnwidth]{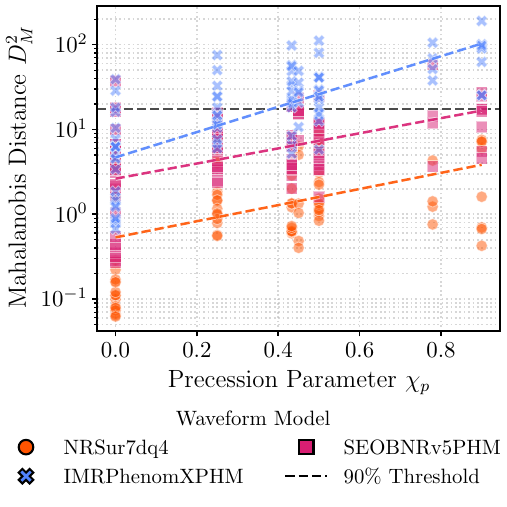}
    \caption{Squared Mahalanobis distance $D_M^2$ as a function of the
    effective precessing spin $\chi_p$ for zero-noise recoveries with the
    three waveform models. The sample contains the 87 common-grid configurations. The horizontal dashed line marks the empirically calibrated 90th-percentile threshold, $\eta_{\rm cal}=\AuditPrecessingThreshold{}$. For each model, the colored dashed trendline is an ordinary least-squares fit of $\log_{10}D_M^2$ as a linear function of $\chi_p$; the lines are descriptive and are restricted to the sampled $\chi_p$ range.}
    \label{fig:spin_sensitivity}
\end{figure}

Figure~\ref{fig:spin_sensitivity} shows the corresponding dependence on $\chi_p$. The \texttt{IMRPhenomXPHM} distribution rises most strongly,
with its median $D_M^2$ already above the calibrated threshold by
\mbox{$\chi_p\simeq0.25$}. \texttt{SEOBNRv5PHM} shows a weaker increase and
remains below the threshold through the intermediate-precession range. The \texttt{NRSur7dq4} control values also increase between the
nonprecessing and precessing subsets, but remain substantially smaller and show no systematic increase with spin magnitude.

Because the retained \mbox{$a_1=0.5$} and \mbox{$a_1=0.9$} subsets contain different
numbers of configurations, we also repeat the comparison using the 26
configurations common to both spin grids, matched in tilt, inclination,
and mass ratio. Within this matched subset, $D_M^2$ increases in all 26
\texttt{IMRPhenomXPHM} recoveries and in 25 of 26
\texttt{SEOBNRv5PHM} recoveries. The median within-configuration ratios, \mbox{$D_M^2(a_1=0.9)/D_M^2(a_1=0.5)$}, are $3.24$ and $2.22$,
respectively. By contrast, only 11 of 26 \texttt{NRSur7dq4} controls
increase, and their median ratio is $0.96$. The matched comparison
therefore confirms that the test-model trend is not solely
attributable to differences in the composition of the two retained spin
subsets, while providing no evidence for a systematic spin dependence
in the control recoveries.

\subsubsection{Mismatch Versus Mahalanobis Bias}
\label{subsec:mismatch_vs_maha_precessing}

We repeat the mismatch-versus-bias comparison using
\(\mathcal{M}_{\mathrm{SNR}^3}\), with the maximization extended over the in-plane spin
rotation \(\alpha\). The considerations of
Sec.~\ref{subsec:mismatch_methods} apply unchanged.

\begin{figure*}[htbp]
    \centering
    \includegraphics[width=\textwidth]{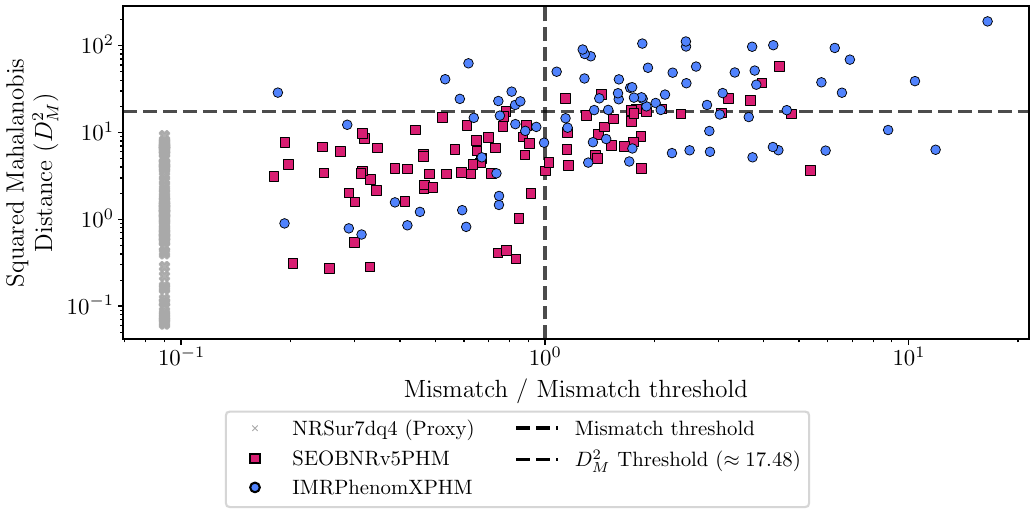}
    \caption{Squared Mahalanobis distance $D_M^2$ versus the SNR$^3$ sensitive-volume waveform mismatch for spin-precessing
    injections. Blue circles denote
    \texttt{IMRPhenomXPHM} and magenta squares denote \texttt{SEOBNRv5PHM}. Gray
    crosses show the \texttt{NRSur7dq4} control injections at an
    arbitrary $x$-position, since same-model recoveries do not define a
    meaningful mismatch. The vertical dashed line at unity marks the standard mismatch threshold, while the horizontal dashed line marks the calibrated 90th-percentile threshold $\eta_{\rm cal}\approx \AuditPrecessingThreshold{}$.}
    \label{fig:mismatch_vs_maha_precessing}
\end{figure*}

\begin{figure}[htbp]
    \centering
    \includegraphics[width=\columnwidth]{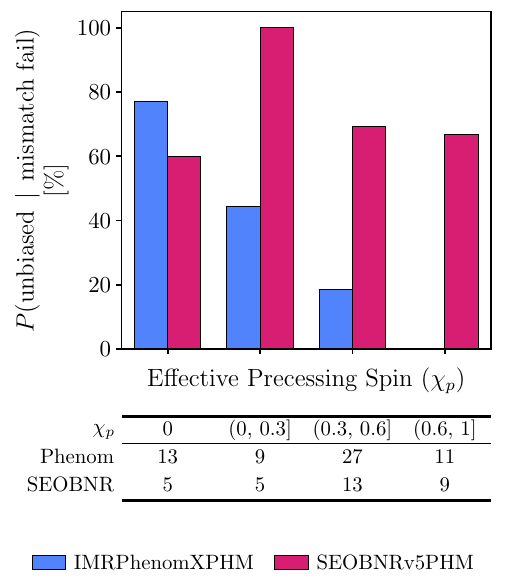}
    \caption{Fraction of zero-noise injections that exceed the single-detector
    SNR$^3$ sensitive-volume mismatch threshold
    $\mathcal{M}_{\mathrm{SNR}^3}>n_p/(2\rho_{\mathrm{1det,eff}}^2)$
    but satisfy $D_M^2\leq\eta_{\rm cal}$, as a function of the effective
    precessing spin $\chi_p$. Data are aggregated into four
    $\chi_p$ bins. The number of mismatch-failing recoveries in each bin ($N$) is tabulated below the axis. \texttt{NRSur7dq4} is omitted because a mismatch against a distinct test
    waveform model is not defined for the same-model controls.}
    \label{fig:mismatch_vs_FAR}
\end{figure}

As in the aligned-spin case (Sec.~\ref{subsec:mismatch_vs_maha_hm}),
a substantial high-mismatch, low-bias population is present
(Fig.~\ref{fig:mismatch_vs_maha_precessing}): of the 92 precessing
test-model recoveries that fail the standard mismatch criterion,
42 (45.7\%) remain below \(\eta_{\rm cal}\).
Table~\ref{tab:mismatch_mahalanobis_contingency} gives the full precessing
counts: eight \texttt{IMRPhenomXPHM} recoveries and one
\texttt{SEOBNRv5PHM} recovery pass the mismatch criterion while exceeding
$\eta_{\rm cal}$.

Using the full waveform dimension $n_p=15$ instead of $n_p=9$ reduces
mismatch failures from 60 to 44 for \texttt{IMRPhenomXPHM} and from 32 to 17
for \texttt{SEOBNRv5PHM}; 14 and 10 of those failures, respectively, still
pass the $D_M^2$ criterion, while 19 and three mismatch-passing recoveries,
respectively, still fail it, preserving both forms of disagreement and the
model ordering in mismatch-failure counts.

Optimization over the in-plane spin rotation $\alpha$ can absorb waveform
differences associated with a shift in spin orientation, reducing the
mismatch. Such a shift can nevertheless contribute to $D_M^2$, which retains
the Cartesian spin components. This provides a possible contribution to
cases with low mismatch but large multivariate bias.

The high-mismatch, low-bias fraction decreases with spin magnitude, from 25
of 50 (50.0\%) mismatch-failing recoveries at \mbox{\(a_1=0.5\)} to 17 of 42
(40.5\%) at \mbox{\(a_1=0.9\)}. Aggregated over the common grid, the corresponding fraction is 19 of 60 (31.7\%) for \texttt{IMRPhenomXPHM} and 23 of 32 (71.9\%) for \texttt{SEOBNRv5PHM}.

Figure~\ref{fig:mismatch_vs_FAR} shows the dependence on precession strength through \(\chi_p\) and separates the two recovery
models. The high-mismatch, low-bias fraction is largest in the zero-tilt subset, which constitutes the lowest \(\chi_p\) bin: 13 of 18 recoveries (72.2\%) remain below \(\eta_{\rm cal}\). This total comprises 10 of 13 (76.9\%) \texttt{IMRPhenomXPHM} recoveries and 3
of 5 (60.0\%) \texttt{SEOBNRv5PHM} recoveries. For
nonzero tilt, the pooled fractions are 12 of 23 (52.2\%) at
\mbox{\(\theta_1=\pi/6\)}, 7 of 24 (29.2\%) at \(\pi/3\), and 10 of 27
(37.0\%) at \(\pi/2\). Thus, the
    decoupling between waveform mismatch and parameter bias is strongest for weakly precessing or nonprecessing configurations.

For \texttt{IMRPhenomXPHM}, this fraction decreases
monotonically across the four plotted \(\chi_p\) bins, \(\{0\}\), \((0,0.3]\), \((0.3,0.6]\), and \((0.6,1]\), from 10 of 13
(76.9\%) to 4 of 9 (44.4\%), 5 of 27 (18.5\%), and 0 of 11 (0\%). This trend indicates that, for \texttt{IMRPhenomXPHM}, failure of the mismatch criterion becomes more closely associated with \(D_M^2\)-defined parameter bias as \(\chi_p\) increases.

The corresponding \texttt{SEOBNRv5PHM} fractions are 3 of 5 (60.0\%), 5 of 5 (100\%),
9 of 13 (69.2\%), and 6 of 9 (66.7\%), and therefore do not exhibit
the same monotonic decline. The largest model-level differences occur in the
two higher-\(\chi_p\) bins, where
\texttt{SEOBNRv5PHM} has a larger fraction of mismatch-failing recoveries
below the $D_M^2$ threshold than \texttt{IMRPhenomXPHM} on the common grid.

\section{Discussion and Conclusions}
\label{sec:discussion_conclusions}

This work introduces an empirically calibrated squared Mahalanobis
distance $D_M^2$ as a covariance-aware, parameter-space diagnostic of multidimensional bias in waveform-model recovery, and applies it to a structured grid of synthetic injections covering both aligned-spin higher-mode models and spin-precessing models. The case for $D_M^2$ rests on three properties: it is defined in parameter space, where waveform-induced bias is realized; it retains the posterior correlations that 1D marginal checks discard; and its operational threshold is anchored empirically in same-model control recoveries within the identical pipeline, rather than in idealized Gaussian assumptions.

The importance of empirical calibration is evident in the
different posterior geometries of the two injection sets. In the 4D aligned-spin
analysis, $\eta_{\rm cal}$ lies close to the $\chi^2_4$ 90th percentile,
but in the 9D precessing analysis it exceeds the nominal $\chi^2_9$ value,
indicating that the precessing control posteriors are not well described
by a 9D Gaussian. Excluding the secondary-spin coordinates reduces this
discrepancy without changing the model ordering or the aggregate
conclusions on the common grid (Appendix~\ref{app:6D_vs_9D}).

Both phenomenological and effective-one-body waveform families
produce biased posteriors primarily in asymmetric, higher-spin
configurations, where subdominant harmonics are strongest
(Sec.~\ref{waveform models}). The presence of events from asymmetric binaries
such as GW190412~\cite{LIGOScientific:2020stg},
GW190814~\cite{LIGOScientific:2020zkf}, GW241011\_233834, and
GW241110\_124123~\cite{LIGOScientific:2025brd} in current catalogs makes correcting these modeling
inaccuracies an immediate observational priority. Within this
regime, the two waveform families differ qualitatively. \texttt{SEOBNRv5HM} shows a more systematic progression toward larger bias
at low $q$, with a persistent offset in $\chi_{\rm eff}$.
\texttt{IMRPhenomXHM} produces a heavier-tailed bias distribution, with
greater non-monotonic variation and the most extreme failures localized
in specific parameter regions. Because the two models have nearly identical
exceedance rates, an aggregate failure fraction does not distinguish
them; for automated pipelines, flagging the parameter regions where
the tail concentrates is therefore more informative than the rate
alone. In the spin-precessing analysis, the separation between the models' \(D_M^2\) distributions increases with precession, with \texttt{IMRPhenomXPHM} producing larger biases than \texttt{SEOBNRv5PHM}, particularly at high \(\chi_p\). At $a_1=0.9$, this ordering compares mutually extrapolated waveforms (Sec.~\ref{waveform models}). Because the sampling-quality cut removes most asymmetric configurations at high
spin and tilt (Sec.~\ref{subsec:precession_sensitivity}), this
high-$\chi_p$ ordering is supported primarily by the more equal-mass
configurations, and the reported exceedance fractions apply to the
common grid rather than the full injection set. These conclusions are not an artifact of the threshold choice: substituting
the posterior-specific thresholds for the control-derived
\(\eta_{\rm cal}\) leaves every aligned-spin classification unchanged and moves
only three precessing recoveries, all for \texttt{SEOBNRv5PHM}, from below
to above the threshold.

Because these analyses are performed in zero noise, the observed trends
isolate systematic differences arising from waveform modeling rather
than fluctuations associated with a particular detector-noise
realization. The aligned-spin, high-spin failures and the ordering of the precessing models therefore demonstrate that waveform systematics alone can produce substantial parameter-estimation biases in these regions of parameter space. These results do not, however, quantify how individual noise realizations may amplify, suppress, or otherwise modify those biases in real observations.

The mismatch comparison addresses a separate question: whether a
waveform-space accuracy criterion predicts the parameter-space bias
obtained in zero-noise inference. We find that waveform mismatch and
parameter bias are only partially coupled
(Secs.~\ref{subsec:mismatch_vs_maha_hm}
and~\ref{subsec:mismatch_vs_maha_precessing}). The standard
indistinguishability criterion is operationally conservative relative to
the calibrated \(D_M^2\) diagnostic: a substantial fraction of
mismatch-failing recoveries remain below \(\eta_{\rm cal}\), consistent with a substantial component of the
waveform error lying orthogonal to the local tangent space of the model
manifold. This conservatism weakens at higher aligned spin. In the precessing set,
the high-mismatch, low-bias fraction is lower at higher spin magnitude and
for tilted configurations than for nonprecessing configurations; for
\texttt{IMRPhenomXPHM} it falls monotonically with $\chi_p$, so that
mismatch becomes a sharper predictor of \(D_M^2\)-defined bias, whereas
\texttt{SEOBNRv5PHM} shows no such monotonic trend. Mismatch is therefore
a signal- and model-dependent proxy for parameter bias rather than a
substitute for a parameter-space diagnostic.

A complementary analytic approach is developed by Thompson
et al.~\cite{Thompson:2025hhc}, who subtract the best-fit residual
contribution from the faithfulness mismatch to estimate the displacement
within the model manifold and derive per-parameter
``bias SNRs'' by optimizing the mismatch with one parameter held
fixed. Applied to aligned-spin, $(2,2)$-only \texttt{IMRPhenomD}
recoveries of NR-surrogate signals, this construction predicts bias
SNRs $5$--$10$ times larger than the naive faithfulness-based
estimate, in qualitative agreement with the mismatch--bias decoupling
we observe empirically across a much wider model and parameter range.
The two approaches are complementary: the parameter-bias SNR is an
analytic accuracy requirement derived from a known true signal,
whereas $D_M^2$ is an a posteriori covariance-aware bias diagnostic
computed from the recovered posterior. Both point to the same mechanism: the conservatism of the standard
criterion is governed by the geometry of the waveform error relative to
the model manifold.

One possible explanation for the widening model gap, which our injection
study cannot test directly, is the frameworks' different prescriptions
for introducing precession. The phenomenological
waveforms used in this study construct precessing signals by ``twisting up'' a
non-precessing signal with frequency-domain Euler angles
\cite{Hannam:2013oca,Schmidt:2010it}, a procedure that relies on
the stationary phase approximation and is not well suited to merger
and ringdown
\cite{Cutler:1994ys,Ramos-Buades:2020noq,Estelles:2021gvs}. The bias we
observe in \texttt{IMRPhenomXPHM} at moderate precession is
consistent with waveform error introduced by this known limitation,
though other framework differences may also contribute. Effective-one-body
models instead introduce precession directly in the time domain by
dynamically rotating the co-precessing modes into the
inertial frame, which avoids the stationary-phase breakdown. Testing this interpretation would require
controlled waveform comparisons that isolate the precession
prescription from other modeling differences.

These known limitations are already targets of active model
development. \texttt{IMRPhenomTPHM} performs the twisting-up construction
in the time domain, avoiding the stationary phase approximation
\cite{Estelles:2021gvs}. The SpinTaylor version of
\texttt{IMRPhenomXPHM} instead computes the precession angles by numerically
integrating the post-Newtonian spin-precession equations, improving the
description of precession relative to the MSA prescription used here
\cite{Colleoni:2024knd}. Its mapping to the frequency domain still uses the
stationary phase approximation. \texttt{IMRPhenomXO4a} incorporates NR-tuned precession
and co-precessing-frame multipole asymmetries
\cite{Thompson:2023ase}, effects whose omission can bias spin
measurements \cite{Kolitsidou:2024vub}. \texttt{IMRPhenomXPNR} combines this
NR-informed merger-ringdown precession and multipole-asymmetry modeling
with the SpinTaylor inspiral evolution, providing a further development
of the frequency-domain framework~\cite{Hamilton:2025xru}. A recent extension of
\texttt{SEOBNRv5PHM} likewise adds equatorial-asymmetric modes
\cite{Estelles:2025zah}, while separate work has identified
mismodeling of the precessing-binary ringdown as a source of
parameter bias, particularly for high-mass, unequal-mass, high-spin,
and strongly tilted systems \cite{Foo:2024exr}. These developments
target the same physical regimes in which our study finds the largest
multivariate biases and are natural candidates for future validation
with the calibrated $D_M^2$ diagnostic.

For parameter-estimation validation, these results motivate using
covariance-aware diagnostics in large-scale injection campaigns to map
the regions of parameter space in which waveform systematics threaten
reliable recovery. Such maps could support catalog-scale analyses by
identifying posterior support in regions that warrant targeted review
as increasing detection rates make exhaustive manual inspection
impractical. For waveform development, the results argue for assessing
parameter-space bias alongside waveform mismatch, particularly in the
precessing, high-spin, and asymmetric configurations that dominate the
failures observed here, where mismatch alone does not reliably describe
how waveform error propagates into inferred parameters. The empirically
calibrated $D_M^2$ provides a practical tool for constructing these
injection-based maps and benchmarking waveform models.

\subsection*{Future Work}

For real observations, the true source parameters are unknown, so the
injection-based $D_M^2$ cannot be evaluated directly. A possible extension
would compare the geometric medians of posteriors obtained with different
waveform models, using a symmetric combination of their covariance matrices
to account for uncertainties and correlations. This would quantify
waveform-dependent disagreement between inferred parameters. Its
interpretation and threshold would require separate calibration using
injections, accounting for the fact that both posteriors are conditioned on
the same data.

Extending the framework to
space-based and next-generation ground-based detectors is a longer-term
direction: the high SNRs and complex morphologies expected in those
settings will place stricter demands on waveform fidelity, and rapid
high-dimensional bias mapping is well suited to flagging where
systematics drive parameter-estimation error.

In the linear-signal approximation, systematic parameter offsets are
approximately independent of SNR while posterior covariances scale as
$\rho^{-2}$, implying $D_M^2\propto\rho^2$. This scaling could provide an
approximate threshold-crossing SNR or bias horizon for each configuration,
following Dhani et al.~\cite{Dhani:2024jja}. Such extrapolations would require
validation where posterior non-Gaussianity or prior boundaries affect the
covariance.

A matched-significance recalibration of the 1D, standard-mismatch, and
multivariate criteria (Appendix~\ref{sec:bias_diagnostics}) would refine the
quantitative disagreement rates. The comparison at a common nominal level
in Appendix~\ref{app:matched_significance} suggests that it would not
alter the qualitative conclusions.

Finally, $D_M^2$ summarizes the posterior geometry through a single
center and covariance, making its interpretation less reliable for
strongly non-Gaussian or severely boundary-truncated posteriors. Future
work should evaluate the calibrated diagnostic in these regimes and
compare it with alternative multivariate approaches, including methods
based on direct density estimation.

\section*{Data and Code Availability}
The derived injection-study results and scripts for computing and calibrating the squared Mahalanobis distance and for computing waveform mismatches are available at \url{https://github.com/sclyne623/Waveform_Systematics_Mapping}. The repository describes the released tables and provides a numerical check of the main results. Recomputing the posterior diagnostics from individual samples requires the original posterior files.

\begin{acknowledgments}
We thank Ashwin Girish for many helpful discussions throughout this project, and Rob Coyne and Derek Davis for helpful comments on the introduction. We are also grateful to Lucy Thomas for a careful internal review of the manuscript.
M.P. is supported by NSF Grants AST-2407453 and PHY-2512902.
S.R.G. and L.P. are supported by a UKRI Future Leaders Fellowship (grant number MR/Y018060/1).
All simulations were run on the UMass-URI UNITY HPC/AI supercomputer, a part of the Massachusetts Green High Performance Computing Center (MGHPCC).

The authors used Claude~\cite{Fable51,Opus55} and Codex~\cite{GPT6-Astra,GPT61-Sol} to assist with code development, organizing analysis outputs, preparing figures, and editing the manuscript, including revisions to the discussion of results. The authors reviewed and verified all AI-assisted code, figures, and text, and take full responsibility for the content of this paper. Access to Claude was provided through Anthropic's Claude Team Plan for Scientists and access to OpenAI models through the ChatGPT for Academic Researchers program.
\end{acknowledgments}

\appendix

\section{Importance Sampling Efficiency and Grid Selection}
\label{app:sampling_efficiency}

The sampling-quality cut introduced in Sec.~\ref{subsec:PE} requires either a native effective sample size of $n_{\mathrm{eff}}\ge5000$ or validation through the weight-clipping diagnostic described below. We detail the diagnostic and its calibration, summarize the resulting grid selection and sensitivity to the retention requirements, and describe the bootstrap uncertainty estimates.

\subsection{Weight-Clipping Diagnostic}
\label{app:weight_clipping}

When an injection fails to reach the $n_{\mathrm{eff}}\ge5000$ threshold, we use weight clipping~\cite{Ionides01062008} as a diagnostic to determine whether the original recovery can nevertheless be retained. For these injections we replace the $k=\lceil\sqrt{N}\rceil$ largest of the $N$ weights by their mean,
\begin{equation}
  w_{\mathrm{clip}}(\theta_i) =
  \begin{cases}
    \displaystyle \frac{1}{k}\sum_{j \in \mathcal{K}} w_j, & i \in \mathcal{K}, \\[1.5ex]
    w_i, & \text{otherwise},
  \end{cases}
  \label{eq:weight-clipping}
\end{equation}
where $\mathcal{K}$ is the index set of those $k$ weights. The clipped weights are subsequently renormalized to unit mean.
Weight clipping biases posterior expectations, since in general
\begin{equation}
  \frac{\int \theta \, w_{\mathrm{clip}}(\theta) q(\theta \mid d) \, d\theta}
       {\int w_{\mathrm{clip}}(\theta) q(\theta \mid d) \, d\theta}
  \neq
  \int \theta \, p(\theta \mid d) \, d\theta .
  \label{eq:weight-clipping-bias}
\end{equation}
Because of this, we do not use the clipped posteriors for our analysis. Instead, we validate these cases by calculating the Jensen--Shannon (JS) divergence~\cite{Lin:1991zzm} between the unclipped Dingo-IS posterior and the clipped posterior. We estimate it for each 1D marginal used in $D_M^2$ from weighted Gaussian kernel density estimates on a common grid of 500 points. If every JS divergence remains below 0.002 nats~\cite{Romero-Shaw:2020owr}, the 1D marginals are stable under clipping. Since this alone does not test correlations between parameters, we also calculate $D_M^2$ and the posterior covariance $\Sigma$ with both sets of weights.

We calibrate the allowed changes in $D_M^2$ and $\Sigma$ using the precessing recoveries, the only set in which the clipping diagnostic is exercised. We quantify the change in $D_M^2$ by its absolute difference divided by the mean of its two values plus the calibrated bias threshold, and the change in $\Sigma$ by the largest absolute log ratio of the two posterior variances along any direction. The mean keeps this comparison symmetric in the two values, while the threshold prevents a small and physically irrelevant change from dominating when both lie far below it. To set limits on both, we use the recoveries with native \mbox{$n_{\mathrm{eff}}\ge10{,}000$}: for each we draw 50 pairs of nonoverlapping subsets, each with $n_{\mathrm{eff}}$ within 5\% of 5000, and evaluate the two comparisons on every pair. Their 95th percentiles give the changes expected from finite sampling alone at the target effective sample size; they are 0.0248 and 0.2246, respectively.

We retain a low-ESS recovery only if clipping raises $n_{\mathrm{eff}}$ to at least 5000, the changes in $D_M^2$ and $\Sigma$ fall within these limits, and clipping does not change whether $D_M^2$ exceeds the calibrated bias threshold. No aligned-spin recovery requires this diagnostic: the one aligned-spin injection that fails the native $n_{\mathrm{eff}}\ge5000$ requirement is excluded outright, so no separate aligned-spin calibration is needed.

\subsection{Grid Selection and Sensitivity}

While Dingo can theoretically achieve $n_{\mathrm{eff}}~\ge~5000$ across the entire parameter space by generating increasingly large batches of proposal samples, doing so in strongly degenerate regions substantially increases computational cost. In highly asymmetric, high-spin, or highly precessing regimes, the proposal distribution must broadly sample complex, heavy-tailed geometries. To preserve the computational efficiency that makes simulation-based inference advantageous for large-scale catalog analysis, we instituted a computational cutoff. Injections that required extended, computationally expensive sampling to reach the $n_{\mathrm{eff}} \ge 5000$ threshold were excluded from the analysis.

The aligned-spin analysis retains 80 of 80 \texttt{NRHybSur3dq8}, 79 of 80
\texttt{IMRPhenomXHM}, and 80 of 80 \texttt{SEOBNRv5HM} recoveries.
Table~\ref{tab:sampling_efficiency} gives the corresponding per-model
retention for the precessing grid. At \(a_1=0.5\), every model retains at
least $92.2\%$ of the injections, whereas at \(a_1=0.9\) retention falls to
between $51.6\%$ (\texttt{IMRPhenomXPHM}) and $85.9\%$ (\texttt{NRSur7dq4}),
leaving \AuditPrecessingHighSpin{} of 64 configurations on the three-model
common grid.
Figures~\ref{fig:precessing_map_a1_05} and~\ref{fig:precessing_map_a1_09} locate these exclusions within the precessing grid and distinguish each model's retained cells from the common grid.

\begin{table}[htbp]
\centering
\caption{Per-model retention of zero-noise precessing-grid injections after
$n_{\mathrm{eff}}$/clipping-diagnostic filtering, broken down by primary spin
magnitude $a_1$. An injection is retained if it either satisfies the native
\mbox{$n_{\mathrm{eff}} \geq 5000$} requirement or passes the joint weight-clipping
diagnostic of Appendix~\ref{app:weight_clipping}. The clipping-pass column counts only
injections rescued by that diagnostic after failing the native
effective-sample-size requirement.
The bottom rows show the common grid, which is
used for the cross-model comparisons in
Sec.~\ref{sec:Spin_Precessing_Models}.}
\small
\resizebox{\columnwidth}{!}{%
\begin{tabular}{lcccccr}
\toprule
Model & $a_1$ & Total & $n_{\mathrm{eff}}$-pass & Clipping-pass & Retained & Retention \\
\midrule
NRSur7dq4      & $0.5$ & 64 & 64 & ---  & 64 & 100.0\% \\
NRSur7dq4      & $0.9$ & 64 & 49 & 6  & 55 & 85.9\%  \\
IMRPhenomXPHM  & $0.5$ & 64 & 58 & 1  & 59 & 92.2\%  \\
IMRPhenomXPHM  & $0.9$ & 64 & 26 & 7  & 33 & 51.6\%  \\
SEOBNRv5PHM    & $0.5$ & 64 & 64 & ---  & 64 & 100.0\% \\
SEOBNRv5PHM    & $0.9$ & 64 & 42 & 11 & 53 & 82.8\%  \\
\midrule
Common grid & $0.5$ & 64 & --- & --- & 59 & 92.2\% \\
Common grid & $0.9$ & 64 & --- & --- & 28 & 43.8\% \\
\bottomrule
\end{tabular}%
}
\label{tab:sampling_efficiency}
\end{table}

We compare the waveform mismatches of the 41 precessing configurations
excluded by the three-model sampling-quality cut with those of the 87
retained on the common grid. For both test models, the median mismatch
among the excluded configurations is more than three times that on the
common grid (Table~\ref{tab:precessing_mismatch_efficiency}). Across
the full precessing grid, both models also have a lower median
test-to-control $n_{\mathrm{eff}}$ ratio above the standard mismatch
threshold than below it.

\begin{table}[htbp]
\centering
\caption{Waveform mismatch and relative sampling efficiency for
zero-noise precessing injections. Median mismatches
($\mathcal{M}_{\mathrm{SNR}^3}$) are reported for the 41 configurations
excluded from the common grid and the 87 retained. For the ESS ratios,
we group all 128 recoveries per test model by whether the mismatch
falls below or above the standard threshold of Sec.~\ref{subsec:mismatch_methods}.
We divide each test model's native $n_{\mathrm{eff}}$ by that of the
\texttt{NRSur7dq4} control at the same grid point. Parentheses give the
number of recoveries in each threshold group.}
\label{tab:precessing_mismatch_efficiency}
\small
\begin{tabular}{@{}lcccc@{}}
\toprule
 & \multicolumn{2}{c}{Median mismatch}
 & \multicolumn{2}{c}{Median ESS ratio} \\
 & \multicolumn{2}{c}{Common grid}
 & \multicolumn{2}{c}{Mismatch threshold} \\
\cmidrule(lr){2-3}\cmidrule(l){4-5}
Model & Excluded & Retained & Below & Above \\
\midrule
\texttt{IMRPhenomXPHM} & 0.030  & 0.0080  & 0.78 (30) & 0.54 (98) \\
\texttt{SEOBNRv5PHM}   & 0.0133 & 0.00394 & 1.00 (64) & 0.64 (64) \\
\bottomrule
\end{tabular}
\end{table}

Across the 64 injections at $a_1=0.9$, recoveries with lower native
$n_{\mathrm{eff}}$ tend to have larger measured $D_M^2$ for both test
models. This trend is weaker among the 28 injections retained on the
common grid. For the lowest-ESS recoveries, uncertainty in the posterior
covariance limits how reliably we can measure $D_M^2$. Nevertheless, all 11
\texttt{SEOBNRv5PHM} recoveries and 26 of the 36 \texttt{IMRPhenomXPHM}
recoveries excluded by the sampling-quality cut exceed $\eta_{\rm cal}$, so the
common-grid exceedance fractions most likely underestimate those of the full
grid.

Because the retained set depends on the clipping diagnostic, we check that the
headline precessing results do not rest on the rescued recoveries. Restricting
the common grid to injections that satisfy the native
$n_{\mathrm{eff}} \geq 5000$ requirement leaves 78 injections (58 at $a_1=0.5$
and 20 at $a_1=0.9$) and moves the calibrated threshold from
$\eta_{\rm cal}=\AuditPrecessingThreshold{}$ to $17.41$. On this reduced set,
\texttt{IMRPhenomXPHM} exceeds the threshold for 41 of 78 injections
(52.6\%) and \texttt{SEOBNRv5PHM} for 9 of 78 (11.5\%), compared with
\AuditPrecessingXPHMFailures{} of \AuditPrecessingCommon{} (\AuditPrecessingXPHMFailurePercent\%) and
\AuditPrecessingEOBFailures{} of \AuditPrecessingCommon{} (\AuditPrecessingEOBFailurePercent\%) on the full common grid of
Sec.~\ref{subsec:global_performance}. The rescued recoveries
therefore do not drive the model ordering or the exceedance fractions. The
aligned-spin analysis contains no rescued recoveries, so the corresponding
check is trivial there.

Relaxing the requirement in the other direction leaves the calibration and the
model ordering unchanged. Lowering the native $n_{\mathrm{eff}}$ requirement to
3000, 2000, and 1000, and removing it entirely, gives common grids of 90, 95,
107, and 128 configurations with recalibrated thresholds of 17.41, 17.41, 17.55,
and 17.59. Across this range \texttt{IMRPhenomXPHM} exceeds the threshold for
between $55.8\%$ and $62.5\%$ of injections and \texttt{SEOBNRv5PHM} for
between $10.5\%$ and $24.2\%$, and no \texttt{NRSur7dq4} control exceeds the
threshold at any cut. The exceedance fractions rise as the cut is relaxed, but
the added recoveries have the least reliable covariance estimates, so these
values do not provide an improved estimate of the full-grid rates.

\subsection{Bootstrap Uncertainty Estimates}
\label{app:bootstrap_uncertainty}

We bootstrap the control set over 1000 resamples. The
resulting 95\% bootstrap interval characterizes the sensitivity of the
estimated median to the finite control set.

Separately, we estimate Monte Carlo uncertainty in each recovery's
truth-to-center $D_M^2$ from 500 weighted Bayesian-bootstrap replicates of
its posterior samples. In each replicate, we multiply the original sample
weights by independent $\mathrm{Exp}(1)$ variates and renormalize them,
then recompute the weighted geometric median, covariance, and $D_M^2$ at
the injected parameters. The 2.5th and 97.5th percentiles of the replicate
$D_M^2$ values define a per-recovery 95\% Monte Carlo interval. This posterior-sample bootstrap is distinct from the control-set
bootstrap used to estimate uncertainty in $\eta_{\rm cal}$.

\section{Sensitivity of \texorpdfstring{$D_M^2$}{D\_M\^{}2} to the Choice of Posterior Center}
\label{app:centrality}

Our analysis adopts the weighted geometric median ($\hat{\mu}$) as the
recovered posterior center. To assess sensitivity to this choice, we
recompute $D_M^2$ using the weighted arithmetic mean and the
saved sample with the highest likelihood (sample MLE). The covariance and underlying
posterior samples are held fixed. We compare all three centers on the same
common grids used in the main analysis: 237 aligned-spin
recoveries and \AuditPrecessingRecoveries{} precessing recoveries. For this
diagnostic we hold the primary geometric-median thresholds fixed at
$\eta_{\rm cal}=\AuditAlignedThreshold$ and
$\eta_{\rm cal}=\AuditPrecessingThreshold$, respectively. The alternative
centers are not separately recalibrated; their above-threshold counts
therefore measure sensitivity to the center at the paper's operating point,
not separately calibrated false-positive rates.

Tables~\ref{tab:centrality_HM} and~\ref{tab:centrality_P} summarize the
resulting 4D and 9D distributions. The last column counts recoveries whose
classification changes relative to the geometric median on the same grid.

\begin{table}[htbp]
\centering
\caption{Sensitivity of $D^2_M$ to the posterior-center estimator on the 79-configuration aligned-spin common grid (237 recoveries), using the fixed primary threshold $\eta_{\rm cal}=\AuditAlignedThreshold$.}
\resizebox{\columnwidth}{!}{%
\input{generated_tables/numerical_audit_centrality_aligned.tex}
}
\label{tab:centrality_HM}
\end{table}

\begin{table}[htbp]
\centering
\caption{As Table~\ref{tab:centrality_HM}, for the \AuditPrecessingCommon{}-configuration precessing common grid (\AuditPrecessingRecoveries{} recoveries), using the fixed primary threshold $\eta_{\rm cal}=\AuditPrecessingThreshold$.}
\resizebox{\columnwidth}{!}{%
\input{generated_tables/numerical_audit_centrality_precessing.tex}
}
\label{tab:centrality_P}
\end{table}

The arithmetic mean and geometric median give similar distances: the median
absolute per-recovery difference is $0.19$ in 4D and $0.30$ in 9D. At the
fixed primary thresholds, changing to the mean alters no aligned-spin
classifications and one of \AuditPrecessingRecoveries{} precessing
classifications. The sample MLE produces larger shifts, changing 11 of 237
aligned-spin and 31 of \AuditPrecessingRecoveries{} precessing
classifications. These fixed-cut changes should not be interpreted as the
result of recalibrating the control threshold for each center. We retain
the geometric median throughout the paper because (i) it is a
rotationally invariant multivariate generalization of the median,
(ii) it is robust to outliers, and (iii) it agrees closely with the mean wherever the
posterior is approximately Gaussian.

\section{Robustness to the Inclusion of Fixed Secondary-Spin Dimensions}
\label{app:6D_vs_9D}

The precessing analysis in the main text computes $D_M^2$ in the 9D subspace $(\ln\mathcal{M}_c, \ln q, s_{1x}, s_{1y}, s_{1z}, s_{2x}, s_{2y}, s_{2z}, \theta_{JN})$. Because every injection in our grid fixes the secondary spin magnitude to \mbox{$a_2 = 0$}, the corresponding posterior directions are constrained almost entirely by the prior. We document here (i) the eigenstructure of the 9D covariance, which determines whether the 9D analysis is numerically defensible without regularization, and (ii) the result of repeating the analysis in the reduced 6D subspace that excludes the fixed secondary-spin block.

The covariance $\Sigma$ is the standard weighted sample covariance
of the Dingo posterior samples (\texttt{numpy.cov(\dots, aweights=weights)});
no shrinkage, diagonal loading, or pseudo-inverse regularization is applied, and we invert the full $\Sigma$ as-is rather than dropping, flooring, or projecting onto a truncated eigenbasis. We diagonalize
$\Sigma$ for each of the retained precessing recoveries. The six largest eigenmodes carry $98.4\%$ of the total posterior
variance (median, with a minimum of $94.0\%$), while the three smallest modes carry a median of $1.6\%$ and at most $6.0\%$
(Table~\ref{tab:eigenspectrum}). The spectrum contains one particularly narrow mode, with a median gap
$\lambda_8/\lambda_9=62.5$. The condition number
$\kappa(\Sigma)=\lambda_1/\lambda_9$ has a median of
$6.2\times10^3$ and a maximum of $5.1\times10^4$, well below the
scale at which double-precision matrix inversion loses meaningful
accuracy. For comparison, in the 4D aligned-spin subspace
$\kappa(\Sigma)$ has a median of $1.7\times10^2$, a 95th
percentile of $3.3\times10^3$, and a maximum of $2.3\times10^4$
across the retained aligned-spin recoveries. The typical aligned-spin
covariance is therefore more than an order of magnitude better
conditioned than in the 9D precessing case, although the worst-conditioned
cases in the two regimes are comparable.

\begin{table}[htbp]
\centering
\caption{Eigenstructure of the 9D posterior covariance $\Sigma$ across the
$N=261$ retained precessing recoveries, supporting the use of the 9D
analysis without numerical regularization. ``Median'' is the median
across recoveries and ``worst case'' is the maximum.}
\resizebox{\columnwidth}{!}{%
\begin{tabular}{lcc}
\toprule
Quantity & Median & Worst case \\
\midrule
Condition number $\kappa(\Sigma)$ & $6.2\times10^{3}$ & $5.1\times10^{4}$ \\
Variance fraction in 3 smallest eigenmodes & $1.6\%$ & $6.0\%$ \\
\bottomrule
\end{tabular}%
}
\label{tab:eigenspectrum}
\end{table}

We then repeat the precessing analysis in the reduced 6D subspace
$(\ln\mathcal{M}_c, \ln q, s_{1x}, s_{1y}, s_{1z}, \theta_{JN})$,
recomputing the geometric median and covariance and using a separately
calibrated threshold in this subspace. The calibrated thresholds are
\mbox{$\eta_{\rm cal}=\AuditPrecessingThreshold{}$} in 9D and \mbox{$\eta_{\rm cal}=11.59$} in 6D. Across
the 87 configurations common to all three models, the principal
aggregate conclusions are unchanged
(Tables~\ref{tab:6D_vs_9D} and~\ref{tab:6D_vs_9D_models}). The model
ranking (\texttt{NRSur7dq4} $<$ \texttt{SEOBNRv5PHM} $<$
\texttt{IMRPhenomXPHM}) is identical, and the aggregate fraction above
the corresponding calibrated threshold changes only from $22.6\%$ in
9D to $23.4\%$ in 6D.

The classification of 249 of the 261 recoveries ($95.4\%$) is
unchanged. All 87 \texttt{NRSur7dq4} control recoveries pass in both
subspaces. For \texttt{SEOBNRv5PHM}, the number of failures increases
from 10 to 14, with five 9D passes becoming 6D failures and one 9D
failure becoming a 6D pass. For \texttt{IMRPhenomXPHM}, the number of
failures decreases from 49 to 47, with two 9D passes becoming 6D
failures and four 9D failures becoming 6D passes. In total, 12
recoveries change classification: seven from a 9D pass to a 6D failure
and five in the opposite direction.

The 6D $D_M^2$ value is smaller than its 9D counterpart for 229 of the
261 recoveries. The median per-recovery shift is $-0.44$ and the mean
shift is $-3.88$. The remaining 32 values increase slightly because
removing the secondary-spin coordinates also changes the recovered
geometric center and covariance structure. Most of the dimensional
scale shift is therefore absorbed by the separate empirical
calibration, although exact injection-by-injection invariance is not
expected.

\begin{table}[htbp]
\centering
\caption{Precessing-set $D_M^2$ statistics in the full 9D subspace and
in the reduced 6D subspace excluding the fixed secondary-spin
components (\mbox{$N=261$} recoveries from 87 common configurations). The final
column gives the fraction above the threshold calibrated in the
corresponding subspace.}
\begin{tabular}{lccc}
\toprule
Subspace & median $D_M^2$ & mean $D_M^2$ & above $\eta_{\rm cal}$ \\
\midrule
9D (full) & 6.00 & 13.73 & 0.226 \\
6D (no $\vec{s}_2$) & 4.72 & 9.86 & 0.234 \\
\bottomrule
\end{tabular}
\label{tab:6D_vs_9D}
\end{table}

\begin{table}[htbp]
\centering
\caption{Per-model mean $D_M^2$ in the 9D and 6D precessing subspaces.
The model ranking is preserved.}
\begin{tabular}{lcc}
\toprule
Model & 9D mean $D_M^2$ & 6D mean $D_M^2$ \\
\midrule
\texttt{NRSur7dq4}     & 2.5  & 2.3  \\
\texttt{SEOBNRv5PHM}   & 8.8  & 7.0  \\
\texttt{IMRPhenomXPHM} & 30.1 & 20.3 \\
\bottomrule
\end{tabular}
\label{tab:6D_vs_9D_models}
\end{table}

\section{Checks at a Common Nominal Level}
\label{app:matched_significance}%

\subsection{Bias Diagnostics and Threshold Conventions}
\label{sec:bias_diagnostics}

To quantify the bias, we apply three diagnostic criteria to each injection: the
1D normalized bias defined below, the standard waveform-mismatch
indistinguishability criterion of Eq.~\eqref{eq:standard-indistinguishability}, and the calibrated multivariate
threshold $\eta_\mathrm{cal}$ of Sec.~\ref{subsec:Mahalanobis_limitations}.

For a given parameter $\theta$, the \emph{1D normalized bias} is
\begin{equation}
  \frac{|\tilde{\mu}_\theta - \theta_0|}{\sigma_\theta},
  \label{eq:1d_bias}
\end{equation}
where $\theta_0$ is the injected value, $\tilde{\mu}_\theta$ is the median of
the 1D marginal posterior, and $\sigma_\theta$ is its standard deviation.
A parameter is flagged as 1D-biased when this quantity exceeds unity.

The three diagnostics introduced above use different threshold
conventions: 1D normalized bias (Eq.~\eqref{eq:1d_bias}) is flagged
when it exceeds unity ($\alpha \approx 0.32$), and the standard
indistinguishability mismatch of
Eq.~\eqref{eq:standard-indistinguishability} is set at the mean of
$\chi^2_{n_p}$, with an upper-tail probability approaching
$\alpha = 0.5$ as $n_p$ increases. The calibrated multivariate
threshold $\eta_{\mathrm{cal}}$ is the median of the per-posterior
90\% Mahalanobis distance boundaries obtained from the same-model
controls. It represents a typical radial boundary enclosing 90\%
of the control-posterior mass, but does not define a frequentist
false-alarm probability of $\alpha = 0.10$. The common threshold also
need not enclose 90\% of each test-model posterior. The comparisons in the
results section therefore evaluate each criterion at its adopted
threshold, not at matched false-alarm probabilities. An analysis
at matched false-alarm probabilities would require calibrating
the sampling distribution of each diagnostic using repeated
same-model control recoveries. The following checks compare the diagnostics
at a common nominal 90\% reference level, with the associated
coverage caveats stated explicitly.

\subsection{Marginal and Joint Parameter Checks}

We first examine whether 1D marginal checks can miss
joint parameter displacements that exceed the calibrated
$D_M^2$ threshold. For each recovery, define
\begin{equation}
    T_{\rm 1D}
    \equiv
    \max_i\left|\frac{\tilde{\mu}_i-\theta_{0,i}}{\sigma_i}\right|,
    \label{eq:matched_1d_statistic}
\end{equation}
where the maximum is taken over
$(\mathcal{M}_c,q,\chi_{\rm eff},\theta_{JN})$ in the aligned-spin analysis
and over
$(\mathcal{M}_c,q,\chi_{\rm eff},\chi_p,\theta_{JN})$ in the precessing
analysis.  A recovery passes the 1D check when
\begin{equation}
    T_{\rm 1D}<z_{0.95}=1.645,
    \label{eq:matched_1d_threshold}
\end{equation}
so that every reported marginal contains the injected value within its
central 90\% interval up to the Gaussian approximation of each marginal.
For the joint check, we use the empirical
Mahalanobis thresholds calibrated from the control populations in the main
analysis: \mbox{$D_M^2=\AuditAlignedThreshold{}$} for aligned-spin recoveries and \mbox{$D_M^2=\AuditPrecessingThreshold{}$} for
precessing recoveries.

On the common zero-noise grids, three of the 57 Mahalanobis-failing
aligned-spin recoveries (5.3\%) nevertheless pass every 1D marginal; all
three are \texttt{IMRPhenomXHM} recoveries.  In the precessing analysis,
\AuditPrecessingStrictOneD{} of the \AuditPrecessingJointFailures{}
Mahalanobis-failing recoveries (\AuditPrecessingStrictOneDPercent\%) pass every 1D marginal,
comprising \AuditPrecessingStrictOneDXPHM{} \texttt{IMRPhenomXPHM} and
\AuditPrecessingStrictOneDEOB{} \texttt{SEOBNRv5PHM}
recoveries.  Table~\ref{tab:strict_1d_counterexamples} lists every
counterexample.  In the precessing comparison, the five reported physical
marginals summarize fewer degrees of freedom than the 9D
Cartesian-spin diagnostic. These cases therefore show that consistency in
the commonly reported marginals does not guarantee consistency under the
full joint diagnostic; they do not by themselves isolate the effect of
joint analysis within a fixed set of coordinates.

\begin{table*}[htbp]
\centering
\caption{Recoveries that pass every reported Gaussian-approximate
central-90\% 1D marginal check but fail
the empirical $D_M^2$ threshold. The precessing rows compare five physical
marginals with the full 9D diagnostic; the aligned-spin rows compare four
physical marginals with the 4D diagnostic, which uses logarithmic masses.
The statistic $T_{\rm 1D}$ is defined in
Eq.~\eqref{eq:matched_1d_statistic}; every row satisfies
$T_{\rm 1D}<1.645$.  A dash denotes the aligned-spin analysis, for which
no tilt angle is defined.}
\label{tab:strict_1d_counterexamples}%
\begingroup
\scriptsize
\setlength{\tabcolsep}{4pt}
\renewcommand{\arraystretch}{1.08}
\input{generated_tables/numerical_audit_strict_1d_rows.tex}
\endgroup
\end{table*}

\input{generated_tables/matched_parameter_spaces_values.tex}
To separate the choice of reported parameters from the use of a joint
diagnostic, we also perform comparisons in identical coordinates. We use
the 5D space
$(\ln\mathcal{M}_c,\ln q,\chi_{\rm eff},\chi_p,\theta_{JN})$
and the 9D space
$(\ln\mathcal{M}_c,\ln q,s_{1x},s_{1y},s_{1z},s_{2x},s_{2y},s_{2z},\theta_{JN})$.
In each space, $T_{\rm 1D}^{(d)}$ is the maximum absolute normalized marginal
bias over precisely those $d$ coordinates, with the same
Gaussian approximation and cutoff $1.645$ as above. We retain the same
\MatchedSpaceControls{} configurations per model and the same posterior-center
and weighting prescriptions. The 5D threshold is recalibrated using the
median of the within-posterior 90th-percentile Mahalanobis radii squared
across the common-grid controls, giving
$\eta_{\rm cal,5D}=\MatchedFiveThreshold{}$; the 9D threshold remains
$\eta_{\rm cal,9D}=\AuditPrecessingThreshold{}$.

Table~\ref{tab:matched_parameter_spaces} lists all recoveries satisfying
$T_{\rm 1D}^{(d)}<1.645$ and $D_{M,d}^2>\eta_{\rm cal,d}$.
There are \MatchedFiveCount{} such recoveries in 5D
(\MatchedFiveXPHM{} \texttt{IMRPhenomXPHM} and
\MatchedFiveEOB{} \texttt{SEOBNRv5PHM}) and
\MatchedNineCount{} in 9D (\texttt{SEOBNRv5PHM}). These matched-coordinate
examples demonstrate that passing every marginal check need not imply
passing the joint diagnostic, although the effect is uncommon for the full
nine-coordinate check on this grid. Individual 90\% marginal checks do not
define a simultaneous 90\% region, and the calibrated joint threshold is
an operational control-based criterion. These comparisons therefore
illustrate disagreement between the diagnostics, rather than equal
overall false-positive rates or an attribution solely to correlations.

\begin{table*}[htbp]
\centering
\caption{Supplementary precessing comparisons using identical coordinates
for the marginal and joint checks. Every row satisfies
$T_{\rm 1D}^{(d)}<1.645$ under the Gaussian approximation, while
$D_{M,d}^2$ exceeds the threshold calibrated in that space:
$\eta_{\rm cal,5D}=\MatchedFiveThreshold{}$ and
$\eta_{\rm cal,9D}=\AuditPrecessingThreshold{}$.
Both comparisons use the same \MatchedSpaceControls{} retained configurations
per model. A configuration may be tested in both spaces; each row reports
its result in the indicated space.}
\label{tab:matched_parameter_spaces}
\begingroup
\scriptsize
\setlength{\tabcolsep}{4pt}
\renewcommand{\arraystretch}{1.08}
\input{generated_tables/matched_parameter_spaces_rows.tex}
\endgroup
\end{table*}

\begin{figure*}[tbp]
    \centering
    \includegraphics[width=\textwidth]{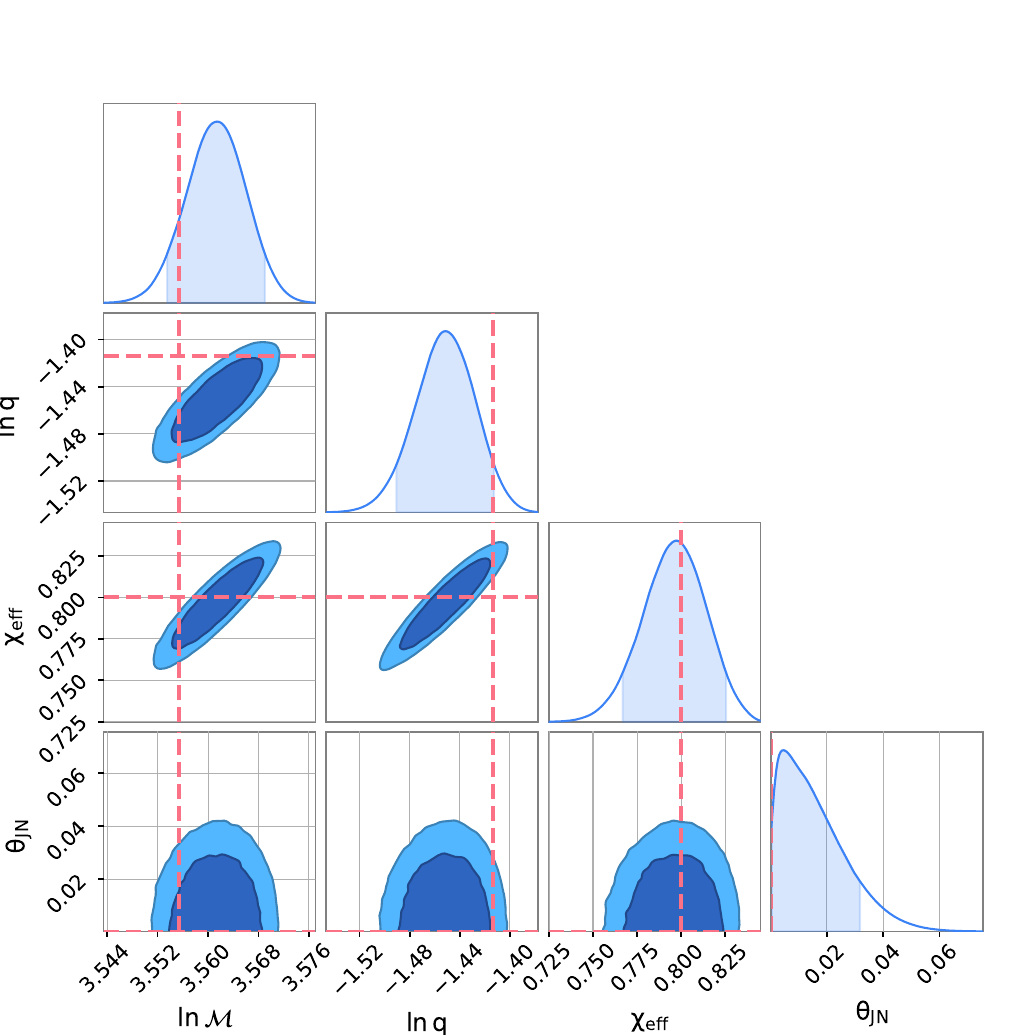}
    \caption{Aligned-spin \texttt{IMRPhenomXHM} recovery for the injected
    high-spin, unequal-mass configuration $\chi_{1,2}=0.8$, $1/q\simeq4.11$, and
    $\theta_{JN}=0$. Blue curves show the 1D posterior
    marginals, blue bands their central 90\% intervals, and the lower-triangle
    panels show joint posterior contours. Dashed pink lines mark the injected
    values. All four 1D checks pass ($T_{\rm 1D}=1.638<1.645$), but the
    4D squared Mahalanobis distance is
    $D_M^2=22.14>\eta_{\rm cal}=\AuditAlignedThreshold{}$. The tilted contours
    illustrate the parameter correlations that the 1D checks discard.}
    \label{fig:aligned_corner_1d_joint_counterexample}
\end{figure*}

Figure~\ref{fig:aligned_corner_1d_joint_counterexample} illustrates the
second aligned-spin counterexample in Table~\ref{tab:strict_1d_counterexamples}.
The injected values fall within all four 1D marginal intervals, while the
full 4D displacement exceeds the calibrated joint threshold.

\begin{table*}[htbp]
\centering
\caption{Disagreement between the 90\% mismatch criterion and the
empirical $D_M^2$ criterion used in the paper.  ``Mismatch flagged'' denotes
$\mathcal{M}_{\mathrm{SNR}^3}>\mathcal{Q}_{0.9}(n_p)/(2\rho_{\mathrm{1det,eff}}^2)$, while
``$D_M^2$ unflagged'' denotes $D_M^2\leq\AuditAlignedThreshold{}$ in the aligned-spin analysis
and $D_M^2\leq\AuditPrecessingThreshold{}$ in the precessing analysis.  The final column is the
fraction of mismatch-flagged recoveries that remain unflagged by $D_M^2$.}
\label{tab:matched_mismatch_changes}%
\begingroup
\small
\setlength{\tabcolsep}{5pt}
\renewcommand{\arraystretch}{1.15}
\begin{tabular}{@{}llrrrr@{}}
\toprule
Regime & Model & $N$
& \shortstack{Mismatch\\flagged}
& \shortstack{Mismatch flagged/\\$D_M^2$ unflagged}
& Fraction \\
\midrule
Aligned spin
& \texttt{IMRPhenomXHM} & 79 & 47 & 21 & 44.7\% \\
& \texttt{SEOBNRv5HM}    & 79 & 55 & 25 & 45.5\% \\
\addlinespace
Precessing
& \texttt{IMRPhenomXPHM} & 87 & 44 & 14 & 31.8\% \\
& \texttt{SEOBNRv5PHM}    & 87 & 18 & 11 & 61.1\% \\
\bottomrule
\end{tabular}
\endgroup
\end{table*}

\subsection{Mismatch and Mahalanobis Checks}

We separately ask whether recoveries that violate a 90\% version of the mismatch
indistinguishability criterion are also identified as biased by the
empirical $D_M^2$ criterion.  At a common nominal level, the
mismatch criterion is
\begin{equation}
    \mathcal{M}_{\mathrm{SNR}^3}
    \leq
    \frac{\mathcal{Q}_{0.9}(n_p)}{2\rho_{\mathrm{1det,eff}}^2}.
    \label{eq:matched_mismatch_threshold}
\end{equation}
Here, $\mathcal{Q}_{0.9}(4)=7.78$ for the aligned-spin analysis and
$\mathcal{Q}_{0.9}(9)=14.68$ for the precessing analysis.  The resulting
thresholds are larger than the mean-$\chi^2$ thresholds by factors of 1.94
and 1.63, respectively.  Table~\ref{tab:matched_mismatch_changes} reports
how often a recovery exceeds this 90\% mismatch threshold while remaining
below the empirical $D_M^2$ threshold used in the paper.

At the common nominal 90\% level, 46 of the 102 mismatch-flagged aligned-spin
recoveries (45.1\%) remain below the empirical $D_M^2$ threshold.  The same
is true for 25 of the 62 mismatch-flagged precessing recoveries (40.3\%).
Thus, even at this common nominal level, the mismatch criterion flags
many recoveries whose parameter displacement remains below the empirical
$D_M^2$ threshold.

\clearpage
\bibliographystyle{apsrev4-2-inspire}
\bibliography{references}

\end{document}

%% file: generated_tables/numerical_audit.tex
\newcommand{\AuditAlignedThreshold}{7.61}
\newcommand{\AuditAlignedControlTruthQuantile}{1.98}

\newcommand{\AuditPrecessingThreshold}{17.48}
\newcommand{\AuditPrecessingControlTruthQuantile}{6.70}

\newcommand{\AuditPrecessingCommon}{87}
\newcommand{\AuditPrecessingRecoveries}{261}
\newcommand{\AuditPrecessingHighSpin}{28}
\newcommand{\AuditPrecessingHighSpinLowQ}{5}
\newcommand{\AuditPrecessingHighSpinHighQ}{23}
\newcommand{\AuditPrecessingHighSpinPercent}{43.8}
\newcommand{\AuditPrecessingJointFailures}{59}
\newcommand{\AuditPrecessingStrictOneD}{22}
\newcommand{\AuditPrecessingStrictOneDPercent}{37.3}
\newcommand{\AuditPrecessingStrictOneDXPHM}{19}
\newcommand{\AuditPrecessingStrictOneDEOB}{3}
\newcommand{\AuditAlignedEOBFullFailures}{31}
\newcommand{\AuditAlignedEOBCommonFailures}{30}

\newcommand{\AuditPrecessingXPHMFailures}{49}
\newcommand{\AuditPrecessingXPHMFailurePercent}{56.3}
\newcommand{\AuditPrecessingEOBFailures}{10}
\newcommand{\AuditPrecessingEOBFailurePercent}{11.5}

%% file: generated_tables/restricted_mode_values.tex
\newcommand{\RMN}{83}

\newcommand{\RMNSixty}{22}
\newcommand{\RMNNinety}{20}

\newcommand{\RMNAbove}{59}

\newcommand{\RMNBelow}{24}
\newcommand{\RMNLowESSWordCap}{Two}

\newcommand{\RMNAboveStay}{58}

\newcommand{\RMFlipModel}{\texttt{SEOBNRv5HM}}
\newcommand{\RMFlipInvQ}{1.78}
\newcommand{\RMFlipDFull}{8.40}
\newcommand{\RMFlipDRestricted}{7.55}
\newcommand{\RMFlipDFixed}{7.71}

\newcommand{\RMNFaceOnXHMWord}{ten}

\newcommand{\RMFaceOnDropMinXHM}{0.3}
\newcommand{\RMFaceOnDropMaxXHM}{7.2}

\newcommand{\RMExDeltaLnL}{22.6}
\newcommand{\RMExRemoved}{26.1}

\newcommand{\RMExDFull}{10.17}
\newcommand{\RMExDRestricted}{10.12}
\newcommand{\RMExDFixed}{9.20}
\newcommand{\RMExResFull}{40.3}
\newcommand{\RMExResRestricted}{17.7}

\newcommand{\RMLnLCorrXHM}{0.98}

\newcommand{\RMLnLRatioXHM}{0.94}

\newcommand{\RMLnLRatioPiSixXHM}{0.72}

\newcommand{\RMMedAbsChangeXHM}{7.8}
\newcommand{\RMLnLCorrEOB}{1.00}

\newcommand{\RMLnLRatioEOB}{1.03}

\newcommand{\RMFixMedInclEOB}{2.0}
\newcommand{\RMFixMaxInclAboveEOB}{4.5}

\newcommand{\RMMedAbsChangeEOB}{3.0}

\newcommand{\RMPiSixFixMed}{12.1}

\newcommand{\RMFaceOnFixMedXHM}{3.3}
\newcommand{\RMNinetyFixMin}{-9.9}
\newcommand{\RMNinetyFixMax}{+41.1}

\newcommand{\RMGridCorrSharedXHM}{0.83}
\newcommand{\RMGridCorrMissingXHM}{0.07}
\newcommand{\RMGridCorrSharedEOB}{0.81}
\newcommand{\RMGridCorrMissingEOB}{0.09}

%% file: generated_tables/numerical_audit_centrality_aligned.tex
\begin{tabular}{lcccc}
\hline
Estimator & median $D_M^2$ & mean $D_M^2$ & above cut & changed \\
\hline
Geometric median & 2.26 & 9.99 & 57 / 237 & 0 \\
Arithmetic mean & 2.49 & 10.03 & 57 / 237 & 0 \\
Sample MLE & 2.15 & 10.98 & 64 / 237 & 11 \\
\hline
\end{tabular}

%% file: generated_tables/numerical_audit_centrality_precessing.tex
\begin{tabular}{lcccc}
\hline
Estimator & median $D_M^2$ & mean $D_M^2$ & above cut & changed \\
\hline
Geometric median & 6.00 & 13.73 & 59 / 261 & 0 \\
Arithmetic mean & 6.19 & 13.83 & 58 / 261 & 1 \\
Sample MLE & 9.69 & 18.35 & 84 / 261 & 31 \\
\hline
\end{tabular}

%% file: generated_tables/numerical_audit_strict_1d_rows.tex
\begin{tabular}{@{}llrrrrrr@{}}
\toprule
Regime & Model & $a_1$ & $1/q$ & $\theta_{JN}$
& $\theta_{\rm tilt}$ & $T_{\rm 1D}$ & $D_M^2$ \\
\midrule
Aligned spin & \texttt{IMRPhenomXHM} & 0.8 & 1 & 0 & -- & 1.174 & 9.248 \\
Aligned spin & \texttt{IMRPhenomXHM} & 0.8 & 4.111 & 0 & -- & 1.638 & 22.137 \\
Aligned spin & \texttt{IMRPhenomXHM} & 0.8 & 4.111 & $\pi/2$ & -- & 1.544 & 8.639 \\
\addlinespace
Precessing & \texttt{IMRPhenomXPHM} & 0.5 & 1 & $\pi/3$ & $\pi/6$ & 1.172 & 18.109 \\
Precessing & \texttt{IMRPhenomXPHM} & 0.5 & 1 & $\pi/3$ & $\pi/3$ & 1.216 & 20.732 \\
Precessing & \texttt{IMRPhenomXPHM} & 0.5 & 1 & $\pi/3$ & $\pi/2$ & 1.339 & 41.030 \\
Precessing & \texttt{IMRPhenomXPHM} & 0.5 & 1 & $\pi/2$ & $\pi/3$ & 1.212 & 23.019 \\
Precessing & \texttt{IMRPhenomXPHM} & 0.5 & 1 & $\pi/2$ & $\pi/2$ & 1.246 & 28.771 \\
Precessing & \texttt{IMRPhenomXPHM} & 0.5 & 2 & $\pi/6$ & $\pi/3$ & 1.564 & 21.857 \\
Precessing & \texttt{IMRPhenomXPHM} & 0.5 & 2 & $\pi/6$ & $\pi/2$ & 1.634 & 41.853 \\
Precessing & \texttt{IMRPhenomXPHM} & 0.5 & 2 & $\pi/3$ & $\pi/3$ & 1.101 & 18.195 \\
Precessing & \texttt{IMRPhenomXPHM} & 0.5 & 2 & $\pi/3$ & $\pi/2$ & 1.197 & 29.520 \\
Precessing & \texttt{IMRPhenomXPHM} & 0.5 & 2 & $\pi/2$ & $\pi/2$ & 1.049 & 22.825 \\
Precessing & \texttt{IMRPhenomXPHM} & 0.5 & 3 & $\pi/6$ & $\pi/6$ & 1.201 & 75.304 \\
Precessing & \texttt{IMRPhenomXPHM} & 0.5 & 3 & $\pi/3$ & $\pi/2$ & 1.273 & 80.103 \\
Precessing & \texttt{IMRPhenomXPHM} & 0.5 & 4 & $\pi/6$ & $\pi/6$ & 1.445 & 32.652 \\
Precessing & \texttt{IMRPhenomXPHM} & 0.5 & 4 & $\pi/3$ & $\pi/6$ & 1.426 & 24.718 \\
Precessing & \texttt{IMRPhenomXPHM} & 0.5 & 4 & $\pi/3$ & $\pi/2$ & 1.559 & 18.176 \\
Precessing & \texttt{IMRPhenomXPHM} & 0.9 & 1 & $\pi/3$ & $\pi/6$ & 1.386 & 28.414 \\
Precessing & \texttt{IMRPhenomXPHM} & 0.9 & 1 & $\pi/3$ & $\pi/3$ & 1.275 & 105.498 \\
Precessing & \texttt{IMRPhenomXPHM} & 0.9 & 4 & $\pi/6$ & 0 & 1.597 & 39.011 \\
Precessing & \texttt{IMRPhenomXPHM} & 0.9 & 4 & $\pi/3$ & 0 & 1.251 & 18.070 \\
Precessing & \texttt{SEOBNRv5PHM} & 0.5 & 2 & $\pi/6$ & $\pi/2$ & 1.521 & 24.803 \\
Precessing & \texttt{SEOBNRv5PHM} & 0.5 & 4 & 0 & $\pi/3$ & 1.260 & 18.734 \\
Precessing & \texttt{SEOBNRv5PHM} & 0.9 & 4 & $\pi/6$ & 0 & 1.315 & 37.098 \\
\bottomrule
\end{tabular}

%% file: generated_tables/matched_parameter_spaces_values.tex
\newcommand{\MatchedSpaceControls}{87}
\newcommand{\MatchedFiveThreshold}{9.703}
\newcommand{\MatchedFiveCount}{7}
\newcommand{\MatchedFiveXPHM}{4}
\newcommand{\MatchedFiveEOB}{3}
\newcommand{\MatchedNineThreshold}{17.480}
\newcommand{\MatchedNineCount}{1}
\newcommand{\MatchedNineXPHM}{0}
\newcommand{\MatchedNineEOB}{1}

%% file: generated_tables/matched_parameter_spaces_rows.tex
\begin{tabular}{@{}llrrrrrr@{}}
\toprule
Space & Model & $a_1$ & $1/q$ & $\theta_{JN}$ & $\theta_{\rm tilt}$ & $T_{\rm 1D}^{(d)}$ & $D_{M,d}^2$ \\
\midrule
5D & \texttt{IMRPhenomXPHM} & 0.5 & 1 & 0 & $\pi/2$ & 1.598 & 11.119 \\
5D & \texttt{IMRPhenomXPHM} & 0.5 & 3 & 0 & $\pi/6$ & 1.148 & 11.668 \\
5D & \texttt{IMRPhenomXPHM} & 0.5 & 4 & $\pi/3$ & $\pi/2$ & 1.559 & 17.870 \\
5D & \texttt{IMRPhenomXPHM} & 0.9 & 2 & $\pi/6$ & 0 & 1.317 & 9.923 \\
5D & \texttt{SEOBNRv5PHM} & 0.5 & 1 & 0 & $\pi/2$ & 1.631 & 9.832 \\
5D & \texttt{SEOBNRv5PHM} & 0.9 & 3 & $\pi/6$ & 0 & 1.179 & 15.227 \\
5D & \texttt{SEOBNRv5PHM} & 0.9 & 4 & $\pi/6$ & 0 & 1.315 & 26.811 \\
\addlinespace
9D & \texttt{SEOBNRv5PHM} & 0.5 & 4 & 0 & $\pi/3$ & 1.273 & 18.734 \\
\bottomrule
\end{tabular}